\documentclass[sigconf]{acmart}

\usepackage{url}
\usepackage{subcaption}
\usepackage{booktabs}
\usepackage{multirow}
\usepackage{tabularx}
\usepackage{array}
\usepackage{tikz}
\usepackage{xcolor}
\usepackage{xspace}
\usepackage{enumitem}

\newif\ifshowrevision
\showrevisionfalse

\newcommand{\rev}[1]{%
    \ifshowrevision
        \textcolor{red}{#1}%
    \else
        #1%
    \fi
}

\AtBeginDocument{%
  }

\setcopyright{acmlicensed}
\copyrightyear{2027}
\acmYear{2027}
\acmDOI{XXXXXXX.XXXXXXX}
\acmConference[CHI '27]{Make sure to enter the correct
  conference title from your rights confirmation email}{May 10--14,
  2027}{Pittsburgh, PA, USA}
\acmISBN{978-1-4503-XXXX-X/2018/06}

\begin{document}

\title{\textit{EmbleMR}: Gaze-Gesture Multimodal Interaction with Real-World Objects in Mixed Reality}

\author{Gangtae Park}
\affiliation{%
  \institution{KAIST}
  \city{Deajeon}
  \country{Republic of Korea}}
\email{gt.park@kaist.ac.kr}

\author{Juyoung Lee}
\affiliation{%
  \institution{KAIST}
  \city{Deajeon}
  \country{Republic of Korea}}
\email{leejuyoung0918@kaist.ac.kr}

\author{Hyunyoung Han}
\affiliation{%
  \institution{KAIST}
  \city{Deajeon}
  \country{Republic of Korea}}
\email{hyhan@kaist.ac.kr}

\author{Jieun Han}
\affiliation{%
  \institution{KAIST}
  \city{Deajeon}
  \country{Republic of Korea}}
\email{jieun@kaist.ac.kr}

\author{Ian Oakley}
\affiliation{%
  \institution{KAIST}
  \city{Deajeon}
  \country{Republic of Korea}}
\email{ian.r.oakley@gmail.com}

\renewcommand{\shortauthors}{Park et al.}

\begin{abstract}
Head-mounted displays (HMDs) continuously sense users' gaze, head, hands, and surroundings, yet object-centric interaction in Mixed Reality (MR) still largely relies on object-anchored GUIs and voice commands. We propose \textit{EmbleMR}, a gaze–gesture multimodal interaction technique that uses gaze to select a target object and hand gestures to specify an action. Through a gesture elicitation study, we derived a user-defined gesture vocabulary for 11 referents and then implemented an open-source pipeline on Android XR that supports a selected, representative set of seven of them. In a user study comparing \textit{EmbleMR} with UI and voice-based baselines, \textit{EmbleMR} was the fastest overall and was never significantly slower than \textit{UI}. Subjective user experience diverged by action: gestures were favored for tasks including follow-up manipulation or multiple targets; \textit{UI} for simple single-step tasks; \textit{Voice+Gaze} for open-ended queries. We use these quantitative and qualitative results to derive design guidelines for object-centric interaction in MR.
\end{abstract}

\begin{teaserfigure}
    \centering
    \includegraphics[width=\textwidth]{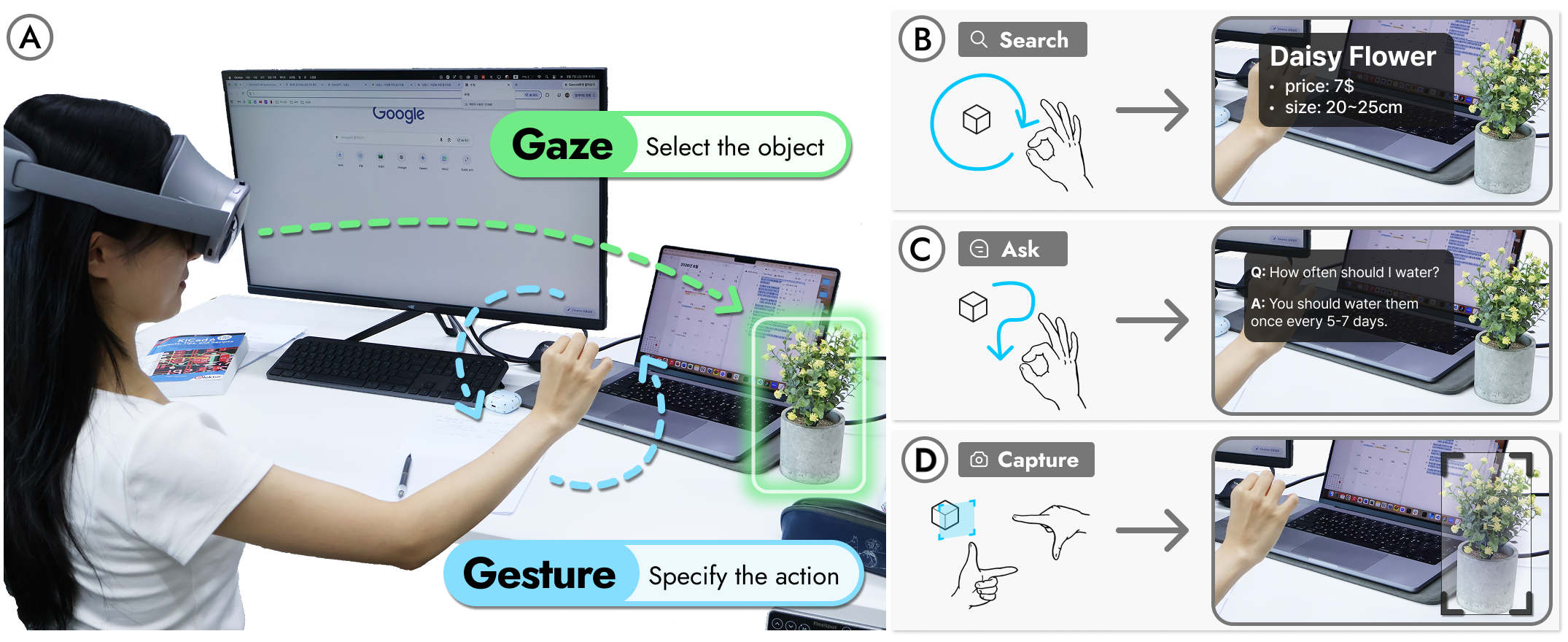}
    \caption{
        \textit{EmbleMR} enables gaze–gesture multimodal interaction with real-world objects in MR. (A) Gaze specifies the target object, while a hand gesture specifies the intended action. (B–D) Examples include \textit{Search} for retrieving object information, \textit{Ask} for object-grounded LLM queries, and \textit{Capture} for photographing a selected object.
    }
    \Description{
        Teaser image illustrate gaze-gesture interaction with real-world object, a potted flower on the table. A headset wearer looks at the flower while gesturing. Three examples show a circular gesture opening search information, a question mark gesture opening a questioning panel, and a two-handed framing gesture placing camera frame.
    }
    \label{fig:teaser}
\end{teaserfigure}



\maketitle

\section{Introduction}
Head-mounted displays (HMDs), ranging from Mixed Reality (MR) headsets to lightweight smart glasses, are becoming increasingly widespread. For example, there are over 170 million VR headset users worldwide~\cite{demandsage2026vr} and XREAL's lightweight AR glasses~\cite{xreal2026}, an emerging product category, sold over 125,000 units in 2025~\cite{biggo2026xreal}. Such HMDs provide an egocentric view of a user's real-world surroundings, enabling new opportunities for context-aware interaction~\cite{grubert2016towards, tian2019enhancing}. Prior work has demonstrated the value of this perspective by supporting situated learning through dynamic object recognition and labeling~\cite{caetano2023arlang, weerasinghe2022vocabulary}, by augmenting physical object interaction through hand and grasp input~\cite{sharma2024graspui, caetano2025graspr}, and, more recently, by combining environmental context with large language model (LLM) based assistance~\cite{lee2024gazepointar, cai2025aiget}. These capabilities are increasingly enabling object-centric tasks, in which users query, log, or perform other digital actions with reference to physical objects in their surroundings~\cite{dogan2024augmented, cai2025aiget}. Several examples have already reached consumers: Galaxy XR's \textit{circle-to-search}~\cite{samsung2025galaxyxr}, for example, allows users to lasso a piece of clothing in the real world and instantly search for its brand or similar products, while Ray-Ban Meta glasses allow users to ask questions about the recipe or nutritional information of a dish in front of them~\cite{meta2025aiglasses}. TeamViewer Frontline's Spatial Workplace allows workers to anchor informational pins to specific components of physical equipment, providing more precise and effective instructions~\cite{teamviewer2026spatial}. Such interactions increase the practical value of HMDs by enabling digital actions to relate to the physical objects around users~\cite{cai2025aiget}.

However, interacting with real-world objects via HMDs is challenging as it involves not only selecting an item of interest but also specifying an \rev{intended} action. Neither operation is trivial---the real world, unlike traditional computer interfaces, is messy and ill-structured, and potential objects of interest may be adjacent, partially overlapping, or occluded~\cite{sidenmark2020outline}. \rev{Even in simpler scenarios when the target objects are visually distinct, the range of actions users may wish to perform is highly diverse.} Examining a bookshelf, \rev{for example, a user} might want to search for one volume online~\cite{chen2011mobile}, translate the title of another~\cite{toyama2014mixed}, or record a voice memo about a third~\cite{quere2024handynotes}. In a shopping scenario~\cite{xu2022arshopping}, \rev{they} might want reviews for one item, nutritional information about another, or a comparison of two similar products~\cite{alvarez2020store}. Prior work on HMD-mediated input with real-world objects has explored two basic approaches for this task: graphical user interface (UI)-based interaction and voice-based interaction with LLM assistants. In UI-based interaction, the user selects objects manually, and the system renders object-anchored menus, buttons, or panels from which users perform further selections to achieve the desired action~\cite{dogan2024augmented}. While effective and familiar, such an approach risks clutter and occlusion by populating a user's view with UI elements (e.g., selection markers) that may not be relevant to their task. Furthermore, such UIs may require repeated selections, potentially resulting in prolonged input times. In contrast, in voice-based interaction, visual interfaces are minimal: users invoke a voice assistant and state their desired action in natural language~\cite{lee2024gazepointar}. However, while expressive, this approach may struggle in environments where the unambiguous language required to specify both the object and the operation may be challenging to articulate. In addition, concerns regarding privacy~\cite{diao2014your} or social acceptability~\cite{aarthi2014social} may limit the applicability of speech input. 


\rev{To address these limitations, this paper explores an alternative approach by proposing \textit{EmbleMR}, a multimodal interaction technique that combines gaze to select real-world objects of interest~\cite{lee2024gazepointar} with hand gestures to select actions~\cite{piumsomboon2013user, chatterjee2015gazegesture}. While these two modalities are well established in contemporary HMD interaction~\cite{spittle2022review}, and their complementary use for virtual target selection is widely documented (e.g., in Gaze + Pinch~\cite{pfeuffer2017gaze}), their combined use to support an extended vocabulary of actions on real-world objects has received little attention. For example, recent work in this area has focused on enabling or refining object selection in display-less smart glasses ~\cite{fashimpaur2025squiggle, zhang2026gazeify}, while earlier work examined how gaze can indicate targets while gestures trigger different elementary operations (e.g., hand translations for swiping, or forming a fist for selection) on desktop graphical user interfaces~\cite{chatterjee2015gazegesture}.} \rev{Inspired by this work, this paper seeks to explore the further potential of this combination of modalities in the context of more general MR interaction with real-world objects. To achieve this, we} conducted a multi-stage research process. Given that designer-defined gesture sets for novel input scenarios may weakly align with users' preferences, associations, or natural behaviors~\cite{piumsomboon2013user, morris2014reducing}, we first conducted a gesture elicitation study (GES)~\cite{wobbrock2009user, villarreal2024brave} to derive a user-centered gesture vocabulary for HMD-based interactions with real-world objects. Next, we selected a subset of the proposed gestures that represent key forms and variations of the full set and implemented these as \textit{EmbleMR}, a gaze-enabled application running on an Android XR HMD, specifically a Samsung Galaxy XR. \rev{We then conducted a lab study to compare the use of our gaze-mediated object-centered gestures with baselines from the literature that employ UI~\cite{dogan2024augmented} and voice-based~\cite{lee2024gazepointar} alternatives, using a typical scenario involving a fixed set of actions and visually well-separated objects.} The results highlight tradeoffs: \textit{EmbleMR} achieved the fastest interaction overall, whereas subjective experience and preference depended strongly on the action. Participants favored \textit{EmbleMR} for actions including follow-up manipulation or multiple targets, \textit{UI} for single direct actions, and \textit{Voice+Gaze} for open-ended \rev{queries}, suggesting that no single modality is universally preferable for object-centric interaction. We close by consolidating our results into a set of recommendations for designing future interaction techniques in this space. 

This paper makes the following contributions:
\begin{itemize}[leftmargin=10pt]
    \item \rev{A systematic account of users' gesture proposals for object-centric actions in mixed reality scenarios, derived from a GES.}
    \item \textit{EmbleMR}, an open-source gaze-gesture multimodal interaction pipeline\footnote{\url{https://github.com/witlab-kaist/EmbleMR}} for the Android XR platform.
    \item \rev{An empirical comparison of \textit{EmbleMR} with UI and voice-based interaction baselines, revealing action-dependent trade-offs and providing design guidance for object-centric interaction in MR.}
\end{itemize}

\section{Related Work}
This section reviews prior work in three key, closely related topics: real-world object interaction in MR, gaze and gesture interaction in MR, and user-defined gesture elicitation. Literature in these areas motivated and informed the design of \textit{EmbleMR} and the methods we used to design, define, and study it. 

\subsection{Real-world Object Interaction in MR}
Recent advances in MR hardware, including gaze tracking, egocentric cameras, and spatial understanding, have enabled interaction techniques that directly reference, augment, or otherwise utilize the physical objects around a user~\cite{grubert2016towards, tian2019enhancing}. A common approach is to recognize physical objects and attach graphical interfaces, such as menus or buttons, that allow users to access object-specific functions. For example, \citeauthor{dogan2024augmented}~\cite{dogan2024augmented} placed contextual menus on physical objects, allowing users to query information, trigger digital actions, and create object-related content. \textit{Reality Proxy}~\cite{liu2025realityproxy}, on the other hand, \rev{generated} abstract virtual user interfaces structured to mimic the salient aspects of real-world objects with the goal of facilitating interaction when the precise specification of target objects is difficult due to constraints such as distance, occlusion, or the close proximity and high density of other objects (e.g., as with books packed along a shelf). \textit{Ubi-TOUCH}~\cite{jain2023ubi} approached the issue from a different perspective and demonstrated how nearby physical objects could be co-opted as props to increase the realism of virtually displayed content. Together, these systems illustrate different ways of connecting physical objects with digital \rev{interfaces. However, introducing graphical controls into the physical environment creates challenges of visibility and accessibility, as controls must not obscure relevant real-world objects or interfere with ongoing activities. While prior work~\cite{li2024situationadapt} has addressed this through context-aware UI placement, such interfaces may still overload users~\cite{wu2024artist}, highlighting the need to carefully manage how digital and physical elements coexist.}


An alternative paradigm for engaging with real-world objects in MR is via conversational interaction with AI assistants. \rev{Voice} allows users to ask object-related queries in natural language while keeping their hands free, and recent wearable systems have demonstrated the potential of modality when combined with the advanced scene understanding enabled by modern Vision-Language Models~\cite{lee2024gazepointar, cai2025aiget}. For example, \textit{AiGet}~\cite{cai2025aiget} combines gaze, environmental context, and LLM-based reasoning to proactively deliver context-relevant information through smart glasses. Similarly, \textit{GazePointAR}~\cite{lee2024gazepointar} combines voice with gaze and pointing to resolve ambiguous references to physical objects during conversational queries. \rev{\textit{Gazeify Then Voiceify}~\cite{zhang2026gazeify} further explores physical object referencing on smart glasses by combining gaze-pinch selection with spoken descriptions of target objects, thereby enabling dialog to correct selection errors.} These systems illustrate the potential of multimodal AI to support effective object interaction. However, reliance on \rev{speech input} places a burden on users to formulate their intended actions, ideally in a way that is precise, concise, and unambiguous. This task may be challenging~\cite{luger2016like, ammari2019music}\rev{, an issue acknowledged by recent formative work exploring how contextual information~\cite{li2024omniactions}, such as where a user is or what they are doing, may reduce this articulation burden by predicting intended digital follow-up actions. Finally, we note that despite its merits,} voice input may also become less suitable in noisy environments, shared spaces, or situations where speaking aloud is socially undesirable~\cite{pandey2021acceptability, parviainen2020experiential}.

The work in this paper is inspired by these approaches and their documentation of the potential of rich, diverse object-grounded MR input, but explores how this can be achieved through a novel mechanism: gaze to select a physical object of interest, combined with a hand gesture to express an intended action.

\subsection{Gaze and Gesture Interaction in MR}
Gaze and hand gestures are already fundamental and widely deployed input modalities for MR systems~\cite{spittle2022review}. Gaze provides a rapid and low-effort means of indicating visual attention and potential interaction intent~\cite{sibert2000evaluation}, whereas hand gestures provide more explicit and expressive input for communicating user commands~\cite{wang2021interaction}. A wide variety of gaze input techniques have been proposed for interface tasks ranging from simple target selection~\cite{kumar2007eyepoint} through control of custom menu widgets~\cite{kim2022lattice} to highly optimized typing~\cite{feng2021hgaze}. A similarly rich literature describes HMD-based gesture input. For example, prior work has developed user-defined gesture vocabularies for augmented reality~\cite{piumsomboon2013user}, explored mid-air techniques for manipulating virtual 3D content~\cite{wacker2019arpen, arora2019magicalhands}, and documented how different hand poses can represent virtual tools to selectively trigger interface functionality~\cite{pei2022hand}. For example, \textit{GraspUI}~\cite{sharma2024graspui} maps commands onto the different hand postures a user forms when grasping an object.

Gesture-sensing and gaze-input capabilities have also been frequently combined. Perhaps most prominently, they power Gaze + Pinch~\cite{pfeuffer2017gaze}, a \rev{relatively mature and well-documented interaction technique~\cite{pfeuffer2024design}} found in several commercial HMDs~\cite{apple2026gestures} that involves looking at virtual targets to indicate a target of interest and pinching to trigger selection. This multimodal combination is particularly useful for addressing the Midas-touch problem, a term referring to the fact that, in gaze-based input, it can be challenging to distinguish glances at an object that seek to observe it from those that seek to select it~\cite{jacob1991use}. The additional explicit input serves to distinguish a deliberate intent to interact from exploratory gaze. The clarity this multimodal technique provides is particularly valuable in visually dense environments where candidate objects may overlap or partially occlude one another~\cite{sidenmark2020outline}. \rev{Extensions to the basic technique have also been proposed. \textit{Gaze+Gesture}~\cite{chatterjee2015gazegesture}, for example, presented interaction techniques that illustrate how gaze-specified on-screen targets can be combined with simple hand gestures (e.g., forming a fist or making a lateral motion) to trigger a limited repertoire of desktop UI actions such as selecting or swiping. Similarly, }recent work on \textit{Squiggle}~\cite{fashimpaur2025squiggle} explore\rev{d how} the effectiveness of gaze-based targeting can be enhanced with spatial information from \rev{a} hand gesture---it \rev{showed} that the size and shape of a gestured lasso can improve segmentation of an object of interest in a cluttered scene. Taken together, these approaches \rev{demonstrate} how hand input can complement gaze by confirming selection intent\rev{,} specifying a target region \rev{or indicating a GUI action}. This paper further develops \rev{these ideas} by exploring the potential of a set of hand gestures to express object-centric \rev{actions for gaze-selected} real-world targets in MR.

\subsection{User-Defined Gesture Elicitation Studies}
User-defined gesture elicitation studies have become a standard methodology for designing user-centered gesture vocabularies in HCI since \rev{they were} introduced to the field by~\citeauthor{wobbrock2009user}~\cite{wobbrock2009user}. In such studies, rather than relying on designer-defined gestures, participants are asked to propose gestures for predefined referents (or actions), allowing gesture sets to emerge from users' own ideas, expectations, and mental models. This methodology has been applied across a wide range of interaction paradigms, including mobile devices~\cite{ruiz2011user}, AR environments~\cite{piumsomboon2013user}, deformable interfaces~\cite{lee2010users, troiano2014user}, and other emerging interactive systems~\cite{seyed2012eliciting, gheran2018gestures}. Recent systematic reviews have noted the popularity of the method and cover more than 260 studies and over 4,000 referents \cite{villarreal2024brave}. Prior work has also identified methodological concerns such as legacy bias, the propensity for participants to propose gestures they have previously used~\cite{morris2014reducing}. Building on this body of work, we apply the gesture elicitation method to the novel domain of referents that manipulate or control real-world objects observed in an MR environment.

\subsection{Summary and Research Questions}
The potential of interacting with real-world objects in MR HMDs is alluring, but current systems supporting this type of interaction rely on GUIs or voice-based systems that can be cumbersome or awkward. Multimodal designs that combine gaze-based object selection with hand gestures to select actions may address these concerns. This paper explores this space through a GES, the implementation of a prototype, and a summative study that evaluates and compares its performance against baselines from prior work. In this way, this paper addresses the following research questions:

\begin{itemize}[leftmargin=10pt]
    \item \rev{\textbf{RQ1:} What gestures do users propose and prefer for real-world object interaction across the selected MR tasks?}
    \item \textbf{RQ2:} How does the combination of gaze plus semantic hand gestures compare with UI and voice-based interaction techniques across different object-centric tasks \rev{in MR} in terms of objective performance and subjective experience?
\end{itemize}

\section{Study 1: Gesture Elicitation}
To address RQ1, we conducted a gesture elicitation study (GES) in which participants proposed hand gestures for 11 object-centric referents in MR. The study was approved by the local IRB and conducted in accordance with institutional ethical guidelines.

\begin{table*}[t]
    \centering
    \caption{\rev{Referent categories and descriptions used in the gesture elicitation study. Reference column lists prior systems or interaction techniques that motivated the inclusion of each referent.}}
    \Description{
        Eleven referents are grouped into Query, Log, and Operate categories. Each row pairs a referent with its description and examples from prior work.
    }
    \label{tab:referents}
    {\sffamily\small
    \begin{tabular}{ccll}
        \toprule
        \textbf{Category} & \textbf{Referent} & \textbf{Description} & \textbf{Reference} \\
        \midrule
        \multirow{4}{*}{Query}
         & Search & Provide summarized information about the target & 
         \textit{circle-to-search}~\cite{samsung2025galaxyxr}, \rev{\textit{XR-Objects}~\cite{dogan2024augmented}} \\
         & Ask & Ask a question to LLM about the target & 
         Ray-Ban Meta glasses~\cite{meta2025aiglasses}, \rev{\textit{XR-Objects}~\cite{dogan2024augmented}} \\
         & Compare & Compare information about two targets & 
         \citeauthor{alvarez2020store}~\cite{alvarez2020store}, \rev{\textit{XR-Objects}~\cite{dogan2024augmented}} \\
         & Translate & Translate target text into a familiar language & 
         \citeauthor{toyama2014mixed}~\cite{toyama2014mixed}, \rev{\textit{MRTranslate}~\cite{mathis2024mrtranslate}} \\
        \midrule
        \multirow{3}{*}{Log}
         & Save & Open a note interface to create and save to the target & 
         \rev{\textit{HandyNotes}~\cite{quere2024handynotes}}, \textit{Sticky Vision}~\cite{brannan2024stickyvision} \\
         & Capture & Capture certain area of the target & 
         Ray-Ban Meta glasses~\cite{meta2025aiglasses} \\
         & Anchor & Save the location of the target and place a pin marker & 
         \textit{Spatial Anchors}~\cite{snap2026spatialanchors}, \rev{\textit{XR-Objects}~\cite{dogan2024augmented}} \\
        \midrule
        \multirow{4}{*}{Operate}
         & Activate & Activate or turn on the target device & 
         \textit{Address and Command}~\cite{vogiatzidakis2022address}, \rev{\textit{IRIS}~\cite{kim2024iris}}\\
         & Deactivate & Deactivate or turn off the target device & 
         \textit{Address and Command}~\cite{vogiatzidakis2022address}, \rev{\textit{IRIS}~\cite{kim2024iris}} \\
         & Set & Adjust or configure target device settings & 
         \textit{Address and Command}~\cite{vogiatzidakis2022address}, \rev{\textit{IRIS}~\cite{kim2024iris}} \\
         & Sense & Receive or sense data from the target device & 
         \textit{Lightanchors}~\cite{ahuja2019lightanchors} \\
        \bottomrule
    \end{tabular}
    }
\end{table*}

\subsection{\rev{Referent Selection}}
\rev{We reviewed both the academic literature and existing systems in commercial MR products to define 11 representative referents that would enable a broad, general-purpose set of typical interactions with real-world objects. Table~\ref{tab:referents} summarizes the referents, provides a brief description of each, and lists one or more articles or products that employ each technique. Our referent set was informed in part by \textit{XR-Objects}~\cite{dogan2024augmented}, a closely related project which groups seven object-centric actions in four categories. We extended this starting point by incorporating referents from additional prior work (e.g., \textit{Set}~\cite{kim2024iris}) and commercial products (e.g., \textit{Capture}~\cite{meta2025aiglasses}), and omitted items that were relatively specific (e.g., add to shopping list). Ultimately, the referents we selected fell into three broad categories: \textit{Query} referents relate to extracting information from or about objects; \textit{Log} referents deal with recording, storing, or placing information relating to objects; and \textit{Operate} referents interacts with IoT devices (e.g., Bluetooth speakers) that support computational control.}

\subsection{\rev{Study Design}}
The study design was guided by three principles—\textit{Production, Priming}, and \textit{Partners}—designed to reduce legacy bias\rev{, or the propensity of participants to propose familiar actions}~\cite{morris2014reducing}. Production requires participants to generate multiple interaction proposals for each referent. In our study, participants were asked to propose two distinct gestures per referent. Priming encourages participants to consider the capabilities of new form factors and sensing technologies, thereby enhancing their creative thinking. Accordingly, we started the study by introducing participants to relevant prior systems, products, and research prototypes. Partners refers to conducting the study in pairs to expand the diversity of ideas. Consequently, our study used pairs consisting of one MR or HCI expert and one non-expert participant, aiming to balance domain knowledge and everyday insight.

\subsection{Participants}
We recruited 20 participants (11 males and 9 females; mean age $=25.40$, $\sigma=3.00$) from a local university and via an online forum. Half of them were MR or HCI experts with an average of more than 2.8 years of research experience, while the other half were non-experts (e.g., with no related research experience). The study lasted approximately two hours, with compensation equivalent to USD 20 in local currency.

\subsection{Procedure}
Participants were invited to a quiet room and seated face-to-face. After providing consent, completing a short demographic survey, and receiving general study instructions, participants underwent a priming session to familiarize themselves with the study design space. We introduced key sensing capabilities of HMDs, including eye tracking and hand tracking. Additionally, we presented prior research on gesture-based interaction~\cite{aigner2012understanding, piumsomboon2013user} and commercial examples (e.g., Meta Neural Band~\cite{kaifosh2025neuromotor}). Participants were also given hands-on experience with the \textit{circle-to-search}~\cite{samsung2025galaxyxr} in Galaxy XR to ground their understanding of real-world object interaction. Next, all 11 referents were briefly introduced before the main elicitation study began. Following this, participant pairs went through each referent one by one in a random order. For each referent, participants first listened to a detailed description, then independently generated two gesture ideas. Afterward, they presented their gestures to their partner. Participants then engaged in a discussion for three minutes, during which they could refine or generate new gesture ideas. Following the discussion, each participant selected their preferred gesture. The selected gesture could be their first proposal, second proposal, one of their partner’s gestures, or a newly created gesture that emerged during the discussion. Their discussion was recorded for later analysis.

\subsection{Findings}
\label{sec:GESfinding}
\subsubsection{Gesture Selection Bias}
We first checked for biases in the production of the final proposed gestures. We examined the number of times each participant opted for one of four selection outcomes: their own first gesture (35.9\%); their own second gesture (20\%); one of their partner's gestures (25\%); or a gesture developed during discussion (19.1\%). In addition, pairs selected the same gesture 57.27\% of the time while their decision differed in the remaining 42.73\% of cases. These distributions suggest that the paired setting encouraged mutual influence without strong dominance by either participant. We also observed no substantial differences between expert and non-expert participants---selection rates for both participant groups were within 2.7\% of the overall proportion for each of the four selection outcomes. We conclude that the gesture selection process was not biased towards the more experienced participants.

\begin{figure*}[t]
    \centering
    \includegraphics[width=1\textwidth]{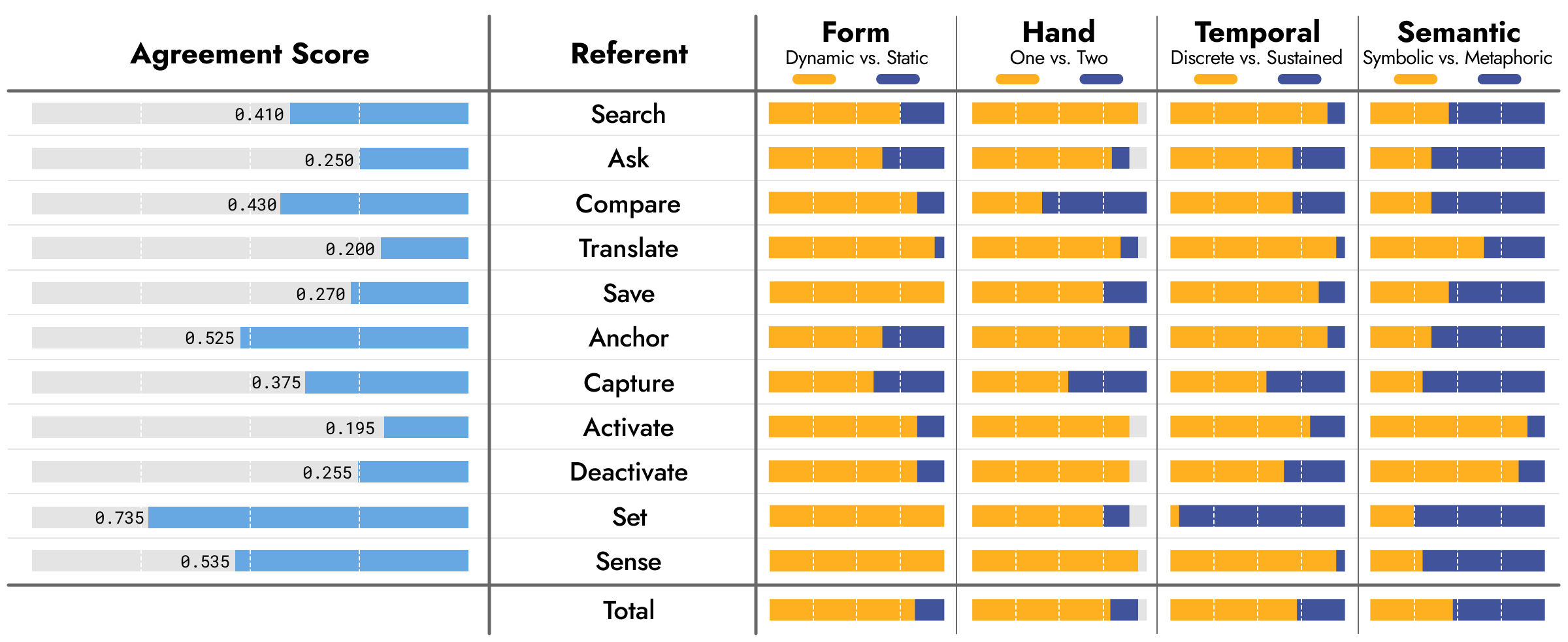}
    \caption{
        Results of the gesture elicitation study. (left)~Agreement scores across referents. Higher agreement scores indicate greater consistency in the gestures proposed by participants. (right)~Distribution of elicited gesture characteristics across referents in terms of form (dynamic vs.\ static), handedness (one-handed vs.\ two-handed), temporal behavior (discrete vs.\ sustained), and semantic mapping (symbolic vs.\ metaphoric). Gray segments in the handedness column indicate proposals that did not involve hand input (e.g., blink eyes). The bottom row shows the overall distribution across all 220 gestures.
    }
    \Description{Horizontal charts show agreement scores and gesture characteristics for eleven referents. Set has the highest agreement, followed by Sense and Anchor. Most gestures are dynamic, one-handed, and discrete. Compare has the largest proportion of two-handed gestures, while Set is predominantly sustained.}
    \label{fig:agreement}
\end{figure*}

\subsubsection{Agreement Score}
\label{Agreement}
To analyze the gestures, we first reviewed and clarified all final proposals. A key issue that emerged in this process is that gestures could include steps to specify objects, rather than simply actions. In such cases, we focused on the motions or poses intended to express the referent itself rather than auxiliary actions used to select or ground a target. For example, if a participant suggested drawing a circle to select a target, followed by a pinning action for the \textit{Anchor} referent, only the pinning motion was retained. After this process, we computed the agreement score proposed by \citeauthor{wobbrock2009user}~\cite{wobbrock2009user} to understand the level of consensus among participants for each referent. This score is calculated with the formula below:
\begin{equation}
A_r = \sum_{i}\left(\frac{|P_i|}{|P_r|}\right)^2
\end{equation}
where $r$ is a referent, $P_r$ is the set of all final \rev{gestures selections for referent $r$ after pairwise discussion}, and $P_i$ represents each cluster of functionally similar gestures. An agreement score of 1 indicates that all participants performed the same intended gesture for a referent, whereas a score closer to 0 indicates greater variability. For example, for the \textit{Capture} referent, three clusters of sizes 10, 5, and 5 resulted in an agreement score of $A_{capture} = (10/20)^2 + (5/20)^2 + (5/20)^2 = 0.375$. The agreement scores are shown in Figure~\ref{fig:agreement}~(left). \textit{Set} ($0.735$) achieved the highest agreement score, followed by \textit{Sense} ($0.535$) and \textit{Anchor} ($0.525$). \textit{Translate} ($0.200$) and \textit{Activate} ($0.195$) showed the lowest agreement.

\rev{The agreement scores reported above were computed from participants' final gesture selections after pairwise discussion. Given that participants could adopt their partner's proposal or develop new gestures during discussion, we further examined whether this process led to greater agreement among participants. We compared the agreement scores computed from the pre-dicussion proposals with those computed from the post-discussion selections. Agreement increased for six referents (\textit{Search, Compare, Anchor, Capture, Deactivate}, and \textit{Sense}; mean change = $+0.073$) and decreased for five (\textit{Ask, Translate, Save, Activate}, and \textit{Set}; mean change = $-0.123$). These results indicate that agreement did not consistently increase following pairwise discussion.}

\subsubsection{Characteristics of Elicited Gestures}
Beyond agreement, we analyzed the structural and semantic characteristics of participants' preferred gestures along four typical categories based on \citeauthor{wobbrock2009user}'s work~\cite{wobbrock2009user}: \textit{form} (dynamic vs. static), \textit{handedness} (one-handed, two-handed, or no hand input), \textit{temporal behavior} (discrete vs. sustained), and \textit{semantic mapping} (symbolic vs. metaphoric). Figure~\ref{fig:agreement}~(right) shows these distributions. Across all 220 preferred proposals, gestures were predominantly dynamic (184/220, 83.6\%), one-handed (175/220, 79.5\%), and discrete (160/220, 72.73\%). However, departures from this overall pattern varied systematically with the referent. For example, \textit{Compare} elicited the largest proportion of two-handed gestures (12/20), likely because the task involves two objects. \textit{Capture} also frequently involved two hands (9/20), typically used to delimit a spatial region of interest, and also sustained input (9/20), typically used to enable adjustments to that specified region. Finally, all \textit{Set} proposals were dynamic, and 19 were sustained---they typically used continuous lateral or rotational hand motion to indicate adjustment of a quantity.

\subsection{Defining the Gesture Vocabulary}
\begin{figure*}[p]
    \centering
    \includegraphics[
        width=\textwidth,
        height=0.95\textheight,
        keepaspectratio
    ]{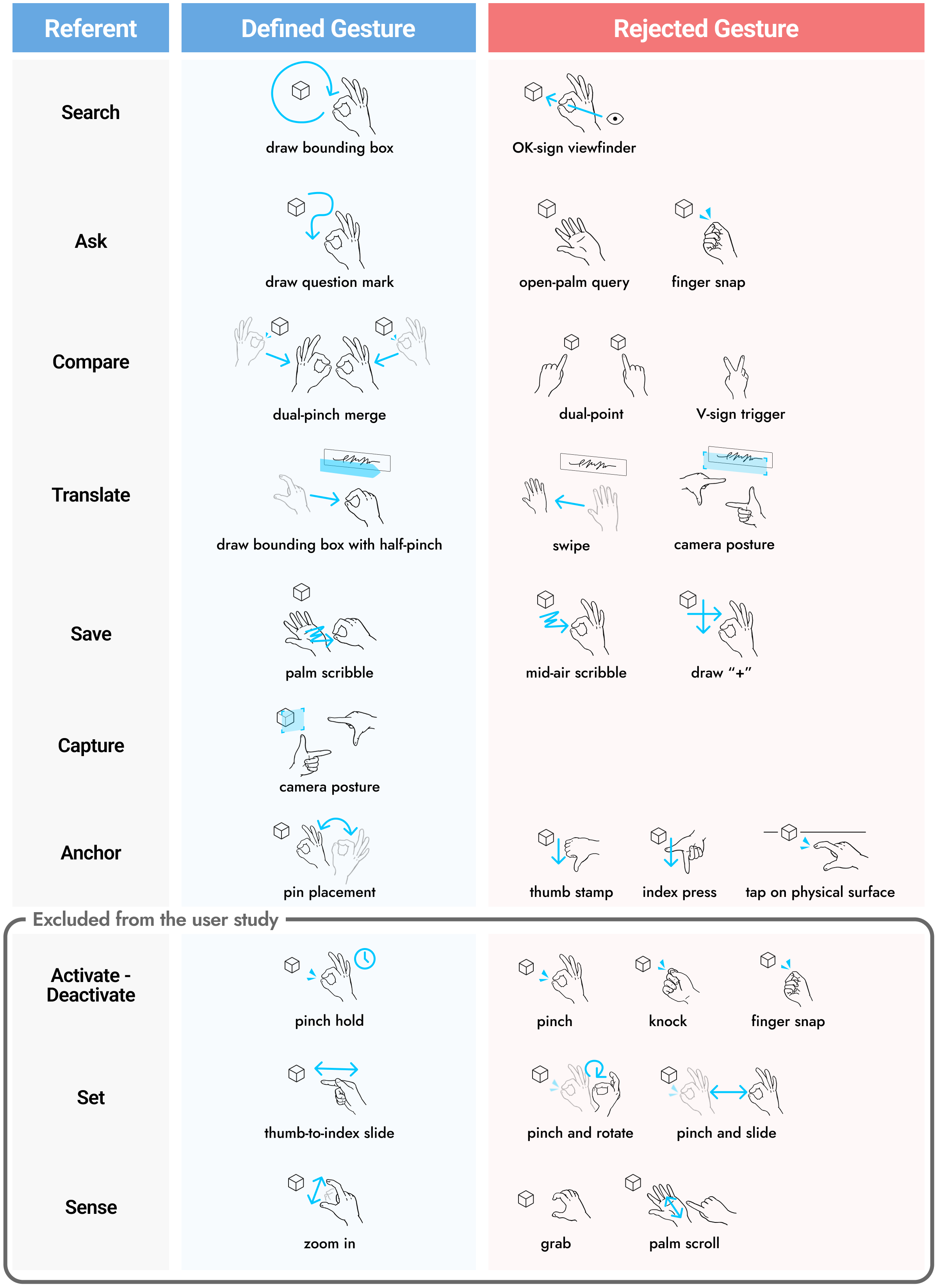}
    \caption{
        User-defined gesture vocabulary derived from Study~1. The \textit{Operate} referents (\textit{Activate-Deactivate}, \textit{Set}, and \textit{Sense}) were not implemented in Study~2.
    }
    \Description{A gesture vocabulary arranged in rows, with selected gestures beside rejected alternatives. Selected gestures include drawing a circle for Search, a question mark for Ask, bringing two pinches together for Compare, drawing a region wih half-pinch for Translate, scribbing above the palm for Save, forming a camera frame for Capture, and placing a pin for Anchor. Bottom rows show pinch-hold, thumb-to-index slide, and zoom-in gestures for Activate-Deactivate, Set, and Sense.}
    \label{fig:gestureset}
\end{figure*}

Agreement scores ranged substantially, a typical outcome from a GES~\cite{villarreal2024brave}. This made it challenging to select a gesture set. We therefore considered both the distribution of elicited proposals and reviewed participant comments and concerns during the partner discussion to inform the selection of the final candidate gesture vocabulary. Participants favored simple interactions and described additional trigger or follow-up motions as cumbersome, particularly for what they perceived to be frequently used functions (e.g., \textit{Search, Translate}, and \textit{Activate}). They also made a number of observations that reflect trends observed in prior work. For instance, they generally preferred one-handed interaction, with several participants simplifying initially proposed two-handed gestures during discussion~\cite{wobbrock2009user}. Participants also worried that gestures resembling everyday movements could be unintentionally triggered~\cite{wu2016user, vogiatzidakis2019frame} and were concerned about performing conspicuous gestures or voice commands in public or shared settings~\cite{pandey2021acceptability, rico2010usable}. Accordingly, we prioritized mappings that reflected recurring participant proposals and preserved their dominant semantic interpretations, while avoiding unnecessary steps in the interaction, minimizing overlap between gestures, and remaining discreet. We also made minor refinements to several selected gestures to improve recognition robustness and consistency while preserving their original semantic mappings, following prior recommendations that user-defined gesture vocabularies should be iteratively refined by considering both elicited preferences and implementation constraints~\cite{xia2022iteratively}. For example, we simplified a question mark shape form selected for \textit{Ask}, dropping the terminal dot and retaining only the hook shape of the main character. Figure~\ref{fig:gestureset} summarizes the resulting gesture vocabulary, including the final selected gestures and prominent alternative candidates. 

\begin{figure*}[t]
    \centering
    \includegraphics[width=1\textwidth]{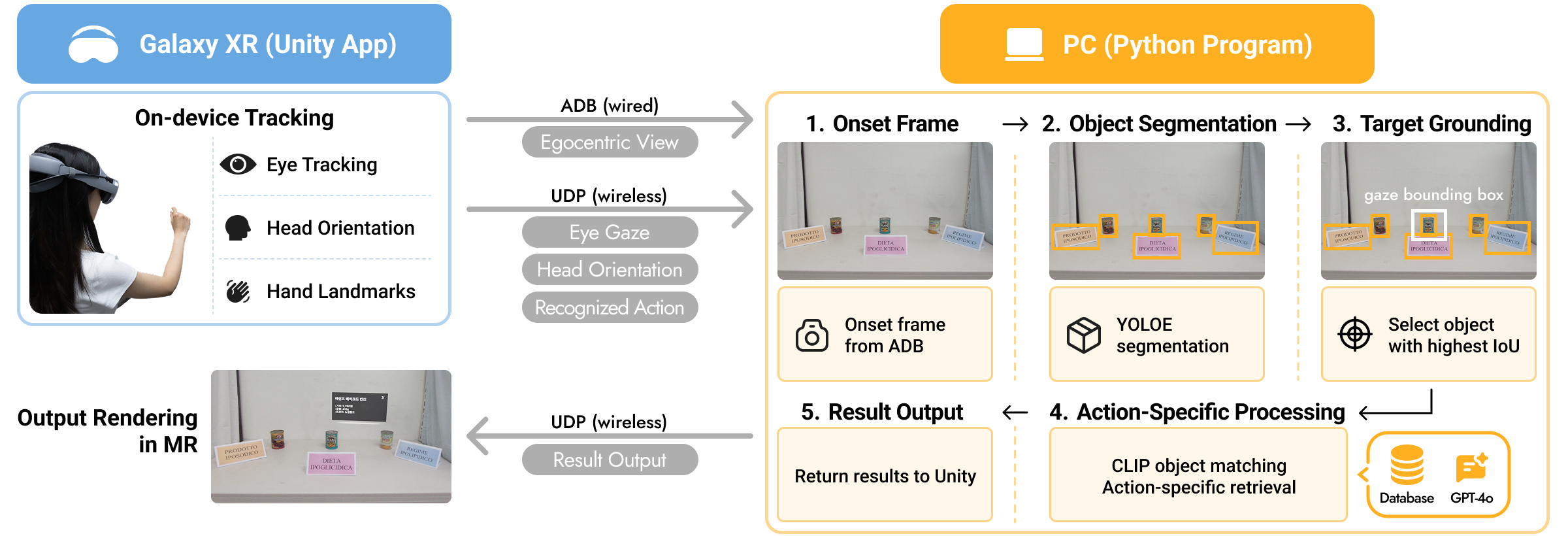}
    \caption{
        System pipeline of \textit{EmbleMR}. The Galaxy XR continuously \rev{tracks} gaze, head orientation, and hand landmarks and recognizes the intended gesture. The PC stores an egocentric frame at gesture onset and accumulates gaze samples until gesture completion. Head-rotation compensation aligns these samples with the onset frame for object targeting. \textit{Search}, \textit{Translate}, and \textit{Compare} retrieve prepared results from an object database after CLIP-based matching, whereas \textit{Ask} uses GPT-4o to generate the answer. The resulting output is then returned to Unity app and rendered in the user's view.
    }
    \Description{A pipeline connects headset sensing and recognition on the left to computer processing on the right. Scene images, gaze, head orientation, and recognized actions feed target grounding and action-specific processing. Database or GPT-4o outputs return to the headset for display beside the target.}
    \label{fig:system_overview}
\end{figure*}

\section{System Design and Implementation}
\label{sec:implementation}
To explore the validity of the proposed gesture set and interaction concept, we implemented \textit{EmbleMR}, a gaze-gesture interaction system on Galaxy XR. The system uses gaze to ground a physical target object and hand gestures to specify the intended object-centric action. This section describes the overall system architecture, gesture recognition, gaze-based object grounding, and a pilot study that refined parameters before the user study. The full system \rev{is available} open source: \url{https://github.com/witlab-kaist/EmbleMR}.

\subsection{System Overview}
Figure~\ref{fig:system_overview} illustrates the overall system pipeline. We divided the implementation between a Galaxy XR Unity application and a connected PC. The Unity application continuously tracks the user's gaze, head orientation, and 21 hand landmarks. Hand gesture recognition is performed directly on the HMD using the tracked hand landmarks (see Section~\ref{gesture_recog}) to determine the corresponding action. The gaze signal and head orientation are then transmitted to the PC over a wireless UDP connection. In parallel, the egocentric view is mirrored to the PC through Android Debug Bridge (ADB), providing the scene image used for object detection and gaze-based target grounding. Once a gesture is recognized, the PC identifies the target object by combining the received gaze logs and head-orientation data with the mirrored egocentric scene. The recognized gesture and grounded target object are then used to invoke the corresponding action-specific process, such as database retrieval or vision-language model inference. Finally, the resulting information is transmitted back to the Unity application and rendered in the MR scene at the spatial location associated with the target object.

\subsection{Gesture Recognizer}
\label{gesture_recog}
\rev{The GES explored gestures for 11 referents, whereas we opted to focus our implementation (and subsequent empirical evaluation) on the seven \textit{Query} and \textit{Log} actions: \textit{Search, Ask, Compare, Translate, Save, Anchor}, and \textit{Capture}. This narrower scope was chosen for several reasons. First, it limited system complexity and, consequently, enabled stable comparison of \textit{EmbleMR} with key baseline techniques in a unified experimental setup. Specifically, the \textit{Operate} referents---\textit{Activate--Deactivate}, \textit{Set}, and \textit{Sense}---entail integration with IoT appliances. This not only requires implementing additional mechanisms for changing or retrieving device states, but also introduces external backend systems that may add variability in system performance (e.g., in device response latency to user actions). Such variations may confound our intended comparisons between input techniques. Moreover, despite this reduction in scope, the selected \textit{Query} and \textit{Log} gestures still demonstrated considerable diversity across the dimensions used to classify gesture proposals in Figure~\ref{fig:agreement} (right). Specifically, they included 6 dynamic and 1 static gesture; 4 one-handed and 3 two-handed; 5 discrete and 2 sustained; and 3 symbolic and 4 metaphoric. This suggests that the reduced set still captures important variability in user proposals. By comparison, the gestures proposed for \textit{Operate} were composed of relatively conventional finger actions such as variations on pinch~\cite{liang2021dualring} (\textit{Activate--Deactivate} and \textit{Sense}) or slide~\cite{kim2025t2iray} (\textit{Set}). Furthermore, gesture-based control of IoT device functionality has attracted significant prior research, with existing work examining the full range of actions we considered: activation/deactivation~\cite{vogiatzidakis2022address, kim2024iris}, adjustment~\cite {vogiatzidakis2022address, kim2024iris}, and access to device state~\cite{ahuja2019lightanchors}. 
Together, these factors suggested that focusing on the \textit{Query} and \textit{Log} gestures would allow us to investigate the core aspects of \textit{EmbleMR}'s interaction concept while maintaining a controlled experimental setup. This decision involved trading off the opportunity to establish its applicability to IoT devices through the \textit{Operate} referents against the benefits of a more focused and reliable evaluation.}

To detect \rev{\textit{Query} and \textit{Log}} gestures, we implemented a finite-state gesture recognizer. \textit{Search, Ask}, and \textit{Anchor} begin with a right-hand pinch and are subsequently classified from the hand trajectory using the Jackknife gesture recognizer~\cite{taranta2017jackknife}. Jackknife was selected because it supports lightweight template matching suitable for real-time recognition. \textit{Compare} similarly starts with a right-hand pinch, but is triggered when a left-hand pinch is detected while the right hand remains in the pinched state. The remaining gestures are recognized using geometric relationships among the tracked hand landmarks. \textit{Save} requires the left palm to be presented toward the user, followed by an oscillating motion of the open right hand above the left palm. \textit{Capture} is recognized when both hands form a camera-frame posture, with the thumb and index finger approximately perpendicular and the remaining fingers folded. \textit{Translate} commences when the right hand forms a \rev{reverse `C'} shape and is confirmed when the thumb and index finger close to form a pinch.


\subsection{Gaze-Based Target Grounding}
\label{sec:calibration}
The gaze coordinates provided by Galaxy XR are represented in the device's three-dimensional coordinate system, whereas \textit{EmbleMR} object detection is performed on the two-dimensional egocentric scene. We therefore implemented a calibration procedure that maps device-space gaze coordinates to screen-space coordinates using a ridge-regression model, following prior work on cross-device gaze calibration~\cite{park2026openeye}. To account for head rotation during gesture execution, we align all gaze samples to the egocentric frame captured at gesture onset using the camera-local gaze direction and the world-space head orientation. Each sample is mapped to screen coordinates by the ridge model, then projected into the onset frame via camera rotation. $\tilde{\mathbf{p}}_t$ denotes the calibrated sample in homogeneous pixel coordinates, $K$ for the intrinsic matrix, and $R_t, R_0$ for the head-orientation rotation matrices at sample time and at gesture onset,
\begin{equation}
    \tilde{\mathbf{p}}_{t\rightarrow 0} \;\propto\; K\,R_0^{\top} R_t\,K^{-1}\,\tilde{\mathbf{p}}_t
\end{equation}
followed by homogeneous normalization. Here $K^{-1}$ projects the pixel into a camera ray, $R_0^{\top}R_t$ rotates it from the sample-time pose into the onset pose, and $K$ re-projects it. As head translation within a single gesture was small relative to the distance to the target objects (1~m), we simply ignored head translation in this calculation.

After gesture completion, we process the stored onset frame using YOLOE segmentation~\cite{wang2025yoloe} to return a set of detected objects. For all actions except \textit{Compare}, we construct a bounding box enclosing all gaze samples mapped into the frame, with 10~pixel padding on each edge to account for gaze-mapping error. For each detected object, we compute the intersection over union (IoU) between its segmentation mask and the gaze bounding box, selecting the object with the highest IoU as the target~\cite{fashimpaur2025squiggle}. For \textit{Compare}, a single gaze bounding box may overlap an intervening object more strongly than either intended target. We therefore group gaze samples in temporal order, starting a new cluster whenever a sample falls more than a subjectively tuned threshold of 80~pixels from the current cluster centroid. To combine revisits to the same region, we merge clusters whose centroids are within 80~pixels and discard clusters with fewer than five samples. We retain two clusters and construct a separate gaze bounding box for each with the same 10~pixel padding. We select the top two targets using the same IoU to gaze bounding box matching criteria. 

\subsection{Action-Specific Processing}
\textit{EmbleMR} implements a number of specific back-up processes to achieve realistic outcomes for each of its seven actions. It uses a pre-registered database of physical objects to achieve object recognition for actions. While the implementation is fully compatible with an online VLM, latency with a limited local model is greatly improved, motivating this implementation choice. Each object of interest is pre-registered in a local database with three cropped reference images and a JSON file containing prepared results for \textit{Search}, \textit{Translate}, and \textit{Compare}. When an object is selected as a target, we encode its masked image crop using EVA-02-CLIP-L/14~\cite{sun2023eva} and compare the resulting embedding against the database reference images using cosine similarity. A tuned matching threshold of 0.55 is used to associate the observed crop with a database object and the action-specific content is retrieved as needed. In addition, for target-relative placement of virtual graphics for \textit{Anchor} and \textit{Save}, the system uses Depth Anything V2~\cite{yang2024depth} to estimate depth and position the virtual content in the scene. Finally, the speech transcripts needed for \textit{Save} and \textit{Ask} are provided by the Galaxy XR's on-device Android speech recognizer; they are passed to GPT-4o~\cite{hurst2024gpt} to process the results of \textit{Ask}.

\subsection{Pilot Study and System Refinement}
We conducted a pilot study with five participants to refine gaze grounding and gesture-recognition parameters before the main study. The pilot supported system tuning rather than hypothesis testing. They first completed gaze calibration and then fixated on a series of targets presented for one second each at random screen locations, following prior evaluation procedures~\cite{park2026openeye, lohr2019evaluating}. Each participant also performed each of the seven gestures ten times. We used these repetitions to collect Jackknife templates for \textit{Search, Ask}, and \textit{Anchor}, tune geometric thresholds for others, and inspect grounding behavior during head and gaze movement. The gaze mapping yielded a mean calibration error of 9.59~px ($SD=2.77$~px), approximately $0.8^\circ$ of visual angle, motivating our selection of a 10-pixel padding margin for the gaze bounding boxes used for object recognition. Additionally, we used head movement behaviors to refine and tune parameters for the head rotation compensation algorithm used during \textit{EmbleMR}'s gaze-based object grounding. 


\begin{figure*}[t]
    \centering
    \includegraphics[width=1\textwidth]{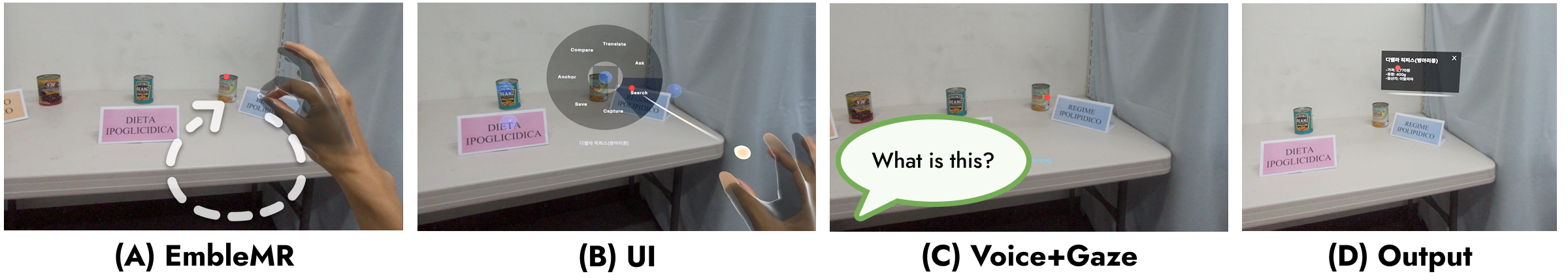}
    \caption{
        Egocentric view of the three modalities evaluated in Study 2. (A)~\textit{EmbleMR}, gaze-gesture multimodal interaction; (B)~\textit{UI}, in which users select an object-anchored target and then choose an action from a virtual pie menu; and (C)~\textit{Voice+Gaze}, in which users issue a spoken command while looking at an object. The red dot in each image indicates the user's gaze point. (D)~shows the output result of \textit{Search} action performed on the rightmost object.
        }
    \Description{Four screenshots show interaction with the same tabletop objects. EmbleMR displays user drawing a gesture, UI presents an object-anchored pie menu, and Voice+Gaze shows a spoken query. The final screenshot shows a Search result panel above the selected object.}
    \label{fig:baseline}
\end{figure*}

\section{Study 2: Contrasting Interaction Techniques}
To address RQ2, we conducted a controlled user study comparing \textit{EmbleMR} with UI and voice-based baselines for real-world object-centric tasks. We examined objective and subjective measures across the three interaction modalities, and conducted post-study interviews to understand participants' preferences and experiences. The study was approved by the local IRB and conducted in accordance with institutional ethical guidelines.

\subsection{Participants}
We recruited 12 participants (5 males and 7 females, mean age $=23.75$, $\sigma=3.91$) from a local university and via an online forum. Participants were all right-handed and had normal or corrected-to-normal vision. Participants also reported their prior experience with the technologies used in the study. Most participants had prior HMD experience: four used HMDs frequently, seven had used them several times, and one had only tried once. In contrast, regular use of voice and gesture-based interaction was limited; eight participants used voice interaction at least once per week, while only five reported regular gesture-based interaction. Voice interaction was mainly used for simple hands-free tasks such as setting alarms or timers, checking information, and controlling a phone, whereas gesture interaction was primarily used for wearable-device control, such as operating earbuds or headphones and responding to notifications. The study lasted approximately 100 minutes, and participants were compensated with the equivalent of USD 30 in local currency. 

\subsection{Study Design}
We employed a $3 \times 7$ within-subjects design with interaction \textit{modality} (\textit{EmbleMR}, \textit{UI}, and \textit{Voice+Gaze}) and input \textit{action} (\textit{Search, Ask, Compare, Translate, Save, Anchor}, and \textit{Capture}) as independent variables. All participants completed every modality-action combination. The order of the seven actions was randomized separately for each participant. Within each action session, each participant experienced each modality in a fixed order. Specifically, modality order was counterbalanced across participants using all six possible permutations.

\subsection{Interaction Modalities}
The modalities used in this study differed only in the mechanism by which objects and actions were selected. Once the target object and action had been determined, all modalities used the same action-specific backend processing and presented the resulting information through the same interface. They operated as follows (See Figure~\ref{fig:baseline}):

\textit{EmbleMR} used the gaze-gesture system described in Section~\ref{sec:implementation}. Participants first visually attended to the target physical object and then performed a hand gesture to select an action. The system recognized the intended action from the hand gesture and inferred the target object from gaze samples collected during input.

\textit{UI} was based on the object-anchored interaction paradigm, \textit{XR-Objects}~\cite{dogan2024augmented}. Each physical object in the environment was segmented and associated with a ``bubble'', or 2.4 degree virtual target that responded to gaze by expanding to 3.2 degrees. To interact, participants first select the bubble corresponding to the object they are interested in with gaze-pinch. An object-anchored panel displaying a pie menu with the available actions then appeared. Participants selected one of the pie menu items to choose an action.

\textit{Voice+Gaze} was implemented based on \textit{GazePointAR}~\cite{lee2024gazepointar}, which combines gaze with natural-language input for real-world object interaction. Participants issued a free-form spoken command describing the intended action while looking at the target object. The gaze point at the end of the query was used to infer the target object using the same processing pipeline deployed in \textit{EmbleMR}. The speech was transcribed on-device using the Android speech recognizer, and a passthrough frame was passed together to GPT-4o, which classified the utterance into one of the seven actions.

\begin{figure*}[t]
    \centering
    \includegraphics[width=\textwidth]{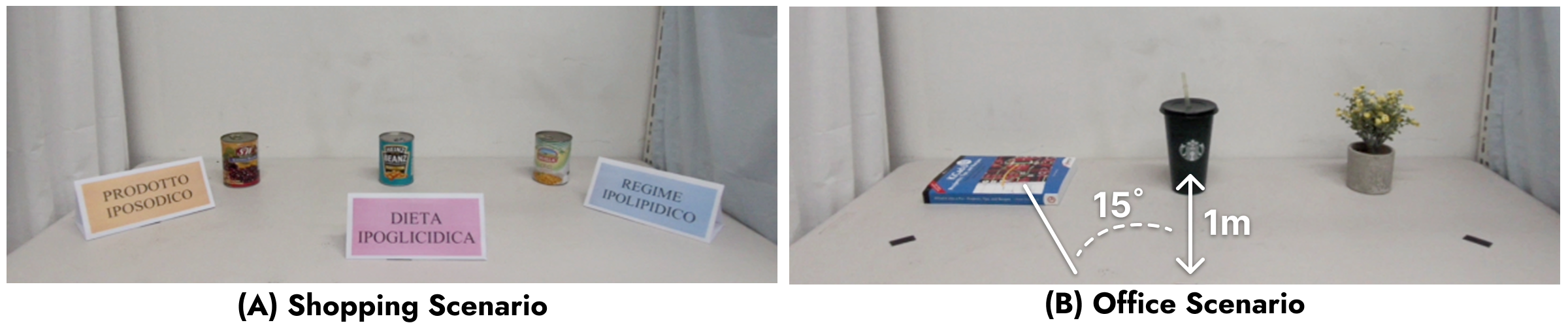}
    \caption{
        The two different scenarios were used in the experiment. (A)~a shopping scenario including three different packaged food items that served as the objects for the \textit{Search, Ask, Compare}, and \textit{Translate} actions. (B)~an office scenario including a book, a tumbler, and a flower pot used for the \textit{Save, Anchor}, and \textit{Capture} actions.
    }
    \Description{Two photographs show the study arrangments: three food cans with Italian labels, and a book, tumbler, and potted flower. Objects are placed side by side. Annotations indicate a viewing distance of one meter and an angular separation of fifteen degrees.}
    \label{fig:exp_setup}
\end{figure*}

\subsection{Task and Experimental Setup}
Figure~\ref{fig:exp_setup} illustrates the experimental setup. \rev{Similar to prior work that evaluated object-centric interactions using a single target object (\textit{GazePointAR}~\cite{lee2024gazepointar}) or multiple non-overlapping objects (\textit{XR-Objects}~\cite{dogan2024augmented}), we arranged objects to minimize target selection ambiguity and focus our evaluation on the differences between interaction modalities for specifying and performing actions on physical objects.} Participants performed study trials while wearing a Galaxy XR and facing three physical objects positioned approximately 1~m away. Adjacent objects were separated by approximately $15^\circ$ of visual angle. We used two physical scenes depending on the action category. For the four \textit{Query} actions (\textit{Search, Ask, Compare}, and \textit{Translate}), three different canned food items were arranged to represent a shopping scenario. To support the \textit{Translate} action, a short phrase written in a foreign language was placed next to each can. For the three \textit{Log} actions (\textit{Save, Anchor}, and \textit{Capture}), a book, a tumbler, and a flower pot were arranged to represent an office desk scenario in which a user wanted to capture information from, or associate information with, their personal items. For all seven actions, participants completed three trials for each modality. For \textit{Compare}, the three trials each involved a different combination of two of the displayed items, while for all other actions, they focused on each one of the items once. The order in which the objects (or object pairs) appeared in the trials was randomized for each participant. In total, each participant therefore completed three trials for every modality-action combination, resulting in $3$ modalities $\times$ $7$ actions $\times$ $3$ objects $= 63$ trials in total.

\begin{table*}[t]
\centering
\caption{Subjective user experience measures used after each referent session. All items were rated on 7-point Likert scales, with higher scores indicating more positive evaluations.}
\Description{Four questionnaire statements assess Ease of Use, Social Acceptability, Physical Demand, and Mental Demand. Demand statements use negative wording so that greater agreement consistently indicates a more positive experience.}
\label{tab:ux_measures}
\sffamily\small
    \begin{tabular}{ll}
        \toprule
        \textbf{Measure} & \textbf{Statement} \\
        \midrule
        Ease of Use & This method was easy to use. \\
        Social Acceptability & I would not feel embarrassed using this method in public places (e.g., office, cafe, or subway). \\
        Physical Demand & This method was NOT physically demanding. \\
        Mental Demand & This method was NOT mentally demanding. \\
        \bottomrule
    \end{tabular}
\end{table*}

\subsection{Measures}
\rev{We collected objective and subjective measures to compare the three interaction modalities. They are detailed below.}

\begin{itemize}[leftmargin=10pt]
    \item \textbf{\rev{Objective measures}}
    \begin{itemize}[leftmargin=10pt]
    
        \item \textit{Interaction Time} was defined as the period from the start of a trial to the time at which the participant's modality-specific input was complete and sent to the back-end system for processing. This intentionally excluded processing and feedback/display time, as these aspects of our system and pipeline were identical across modalities.
        
        \item \textit{Interaction Errors} were recorded as referent recognition errors and target object selection errors during each trial. Because participants could retry an interaction, a single trial could include multiple errors.
    \end{itemize}
    
    \item \textbf{\rev{Subjective measures}}
    \begin{itemize}[leftmargin=10pt]
    
        \item \textit{User experience ratings}. After completing all three modalities for each action, participants evaluated each modality using four 7-point Likert-scale items: Ease of Use, Social Acceptability, Physical Demand, and Mental Demand (Table~\ref{tab:ux_measures}). \rev{We selected this minimal set of four items to avoid response fatigue (and its associated biases) that might emerge with longer question sets; even this brief questionnaire required 84 item responses per participant ($4$ questions $\times$ $3$ modalities $\times$ $7$ referents). In addition, the questions followed the direct ease-of-use assessments previously reported for one of our baselines~\cite{dogan2024augmented}, potentially facilitating comparison. The demand items were phrased in terms of the absence of demand so that stronger agreement consistently indicated a more favorable experience.} 
        
        \item \textit{Preference rankings}. Participants ordered the three modalities according to their overall preference for the action\rev{, again following metrics previously reported for one of our baseline techniques~\cite{dogan2024augmented}.}
        
        \item \textit{Qualitative interview}. After completing trials for all seven actions, participants took part in a semi-structured interview. We asked about overall and task-specific preferences, perceived advantages and disadvantages, target-selection confidence and feedback, error recovery, behavioral adaptation, and preferences for real-world, long-term, and hybrid use. Follow-up questions were used to clarify any notable experiences highlighted by participants. The full interview protocol is provided in Appendix~\ref{app:interview}
        
    \end{itemize}
\end{itemize}

\subsection{Procedure}
The study was conducted in a quiet and otherwise empty office. After providing consent and completing the pre-study questionnaire, participants were introduced to the seven actions and shown their expected outputs. They then put on the Galaxy XR headset and completed the built-in eye-tracking calibration, followed by our additional gaze calibration procedure described in Section~\ref{sec:calibration}. They were given up to 10 minutes to practice with any of the three interaction modalities and the full set of actions. After indicating they were ready to continue, they began their first set of trials. At the beginning of each trial set, the experimenter briefly stated the goal and current input modality. Prior to each trial, the experimenter verbally indicated which target object was the current focus. The system then presented a 3-second countdown followed by an auditory beep, which marked the start of the trial. The trial ended when the interaction was successfully completed, and the system produced an appropriate response corresponding to the current action. After completing all trials in all modalities for an action, participants completed a subjective evaluation and preference ranking. After completing all actions, participants took part in a semi-structured interview about their experiences with the three interaction modalities. Interviews were audio-recorded for qualitative analysis. 


\begin{figure*}[t]
    \centering
    \includegraphics[width=\textwidth]{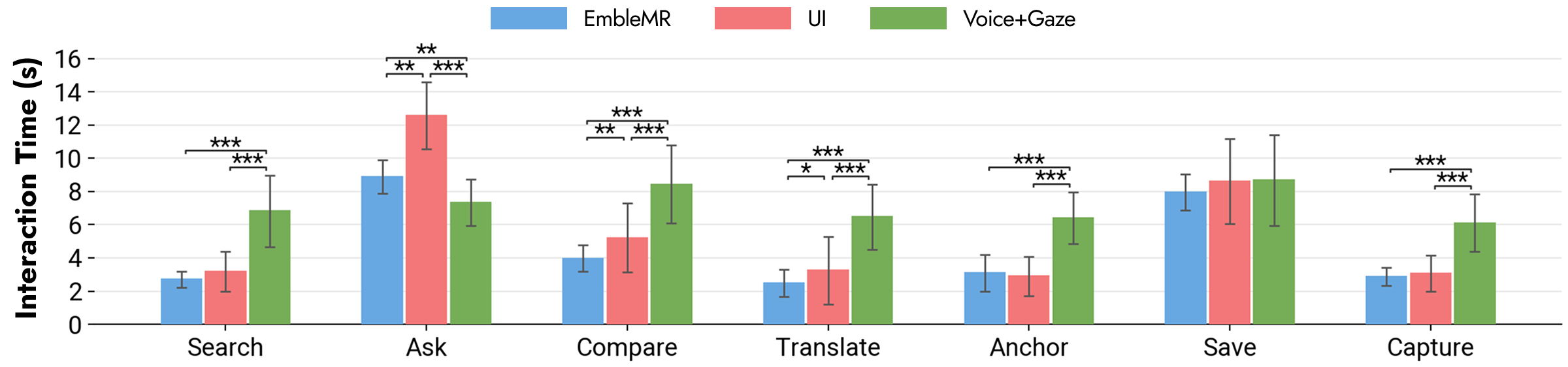}
    \caption{Mean Interaction Time by \textit{action} and \textit{modality} ($N=12$). Error bars show $\pm 1~SD$\, and brackets indicate significant pairwise differences within each referent (ART-C, Holm-corrected; $^{*}p<.05$, $^{**}p<.01$, $^{***}p<.001$).}
    \Description{Grouped bars compare interaction time in seconds across seven actions and three modalities. Voice+Gaze takes longest for five actions but is fastest for Ask. Save shows similar times across modalities. EmbleMR is fastest overall and never significantly slower than UI has the samllest variability across all actions.}
    \label{fig:time_result}
\end{figure*}

\subsection{Results}
\label{sec:results}
\subsubsection{Interaction Time}
Figure~\ref{fig:time_result} summarizes the mean interaction time results per \textit{action} and \textit{modality}. Shapiro-Wilk tests indicated that interaction time deviated from normality. We therefore conducted a two-way Aligned Rank Transform (ART) ANOVA~\cite{wobbrock2011aligned} with \textit{action} and \textit{modality} as fixed effects and \textit{participant} as a random intercept (see Table~\ref{tab:stat-overall}). The results revealed significant main effects of both \textit{action} ($F(6,220)=109.37$, $p<.001$, $\eta_p^2=.749$) and \textit{modality} ($F(2,220)=145.57$, $p<.001$, $\eta_p^2=.570$), and also a significant interaction ($F(12,220)=19.57$, $p<.001$, $\eta_p^2=.516$). Overall, \textit{EmbleMR} was the fastest modality, followed by \textit{UI} and then \textit{Voice+Gaze} (all pairwise $p<.001$). In addition, \textit{EmbleMR}'s interaction time data showed the lowest standard deviation across all actions; performance with \textit{EmbleMR} was stable across participants. We did not further analyze the differences between actions; they are not meaningfully comparable, as it is self-evident that some actions require less time to execute (e.g., \textit{Search}) than others (e.g., \textit{Ask}, which required a follow-up voice query). However, the significant interaction indicates that the optimal time to execute actions was achieved by different modalities for different actions---a finding also borne out by visual inspection of Figure~\ref{fig:time_result}.

To explore these variations, we conducted action-specific pairwise comparisons between modalities using the ART-C method~\cite{elkin2021aligned} with Holm correction (see Table~\ref{tab:stat-pair}). These showed that \textit{Voice+Gaze} was significantly slower than both \textit{EmbleMR} and \textit{UI} for \textit{Search, Compare, Translate, Anchor}, and \textit{Capture} (all $p<.001$), taking approximately twice as long as either alternative (e.g., \textit{Search}: \textit{EmbleMR} $M=2.71$\,s, \textit{UI} $M=3.19$\,s, \textit{Voice+Gaze} $M=6.82$\,s). The pattern was reversed for \textit{Ask}, where \textit{Voice+Gaze} ($M=7.34$\,s) was significantly faster than both \textit{EmbleMR} ($M=8.90$\,s, $p=.002$) and \textit{UI} ($M=12.57$\,s, $p<.001$). In addition, \textit{EmbleMR} was significantly faster than \textit{UI} for \textit{Ask} ($M=8.90$ vs.\ $12.57$\,s, $p=.003$), \textit{Compare} ($M=3.98$ vs.\ $5.22$\,s, $p=.009$), and \textit{Translate} ($M=2.48$ vs.\ $3.25$\,s, $p=.042$). Finally, \textit{Save} was the only action in which the three modalities did not differ (\textit{EmbleMR} $M=7.96$\,s, \textit{UI} $M=8.60$\,s, \textit{Voice+Gaze} $M=8.68$\,s; all $p>.99$).

\rev{\subsubsection{Interaction Errors}
Error counts were highly skewed, including zero target-selection errors for the \textit{UI} and high error rates for \textit{Voice+Gaze} during \textit{Compare} actions. Given these distributions, we opted not to conduct formal statistical comparisons. Instead, we provide a detailed descriptive analysis of error counts in Appendix~\ref{app:error}.}

\begin{figure*}[t]
    \centering
    \includegraphics[width=\textwidth]{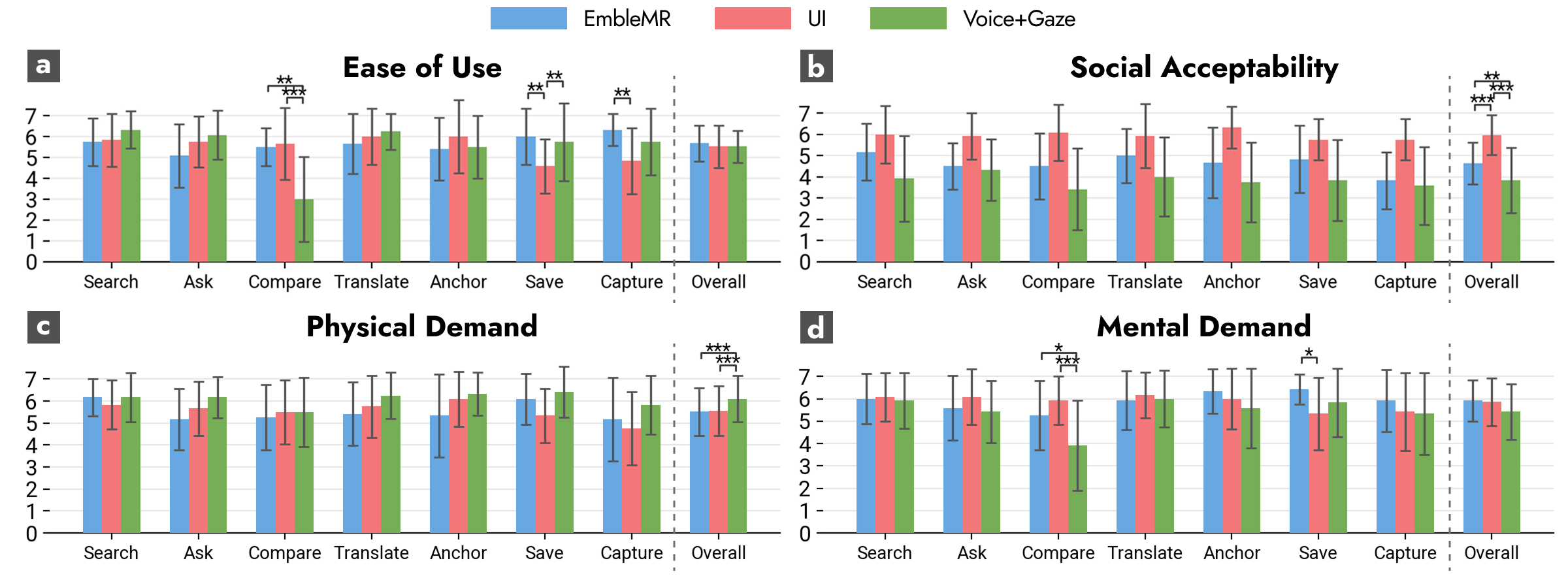}
    \caption{Subjective ratings of (a)~Ease of Use, (b)~Social Acceptability, (c)~Physical Demand, and (d)~Mental Demand by \textit{action} and \textit{modality} ($N=12$; 7-point Likert, higher is more positive). Bars show means with $\pm 1~SD$ error bars; the rightmost group Overall averages across the seven actions. Brackets indicate significant pairwise differences (ART-C, Holm-corrected; $^{*}p<.05$, $^{**}p<.01$, $^{***}p<.001$): for measures with a significant interaction (a, d), brackets are shown within each \textit{action}, whereas for measures with only a main effect of \textit{modality} (b, c), brackets are shown on the Overall group.}
    \Description{Four grouped bar chars show Ease of Use, Social Acceptability, Physical Demand, and Mental Demand by action and overall. Higher ratings indicate more positive experiences. UI receives the highest overall social acceptability ratings, while Voice+Gaze ratings lowest. EmbleMR receives higher Ease of Use ratings than UI for Save and Capture.}
    \label{fig:ux_results}
\end{figure*}

\begin{figure*}[t]
    \centering
    \includegraphics[width=\textwidth]{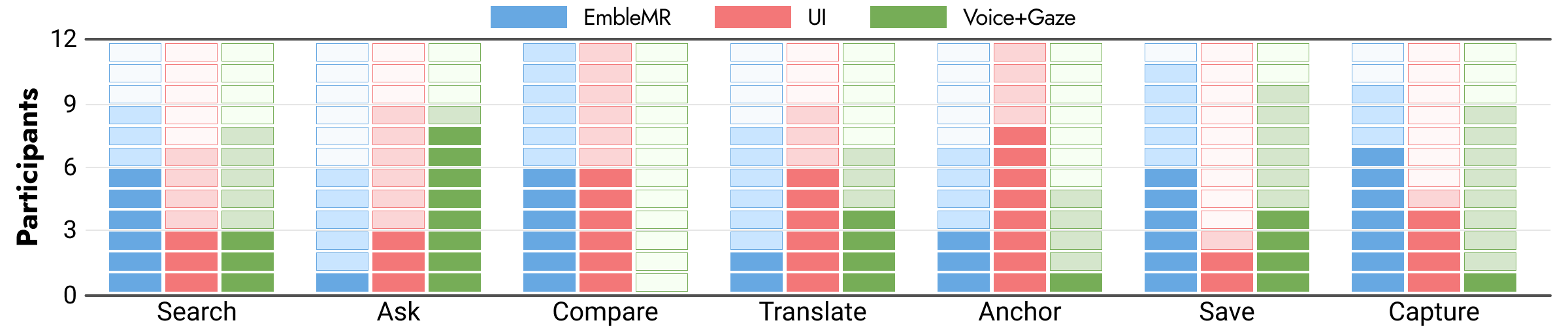}
    \caption{Preference rankings by \textit{action} and \textit{modality} ($N=12$). Each box shows the number of participants who ranked the method first (darkest), second, and third (lightest) for that \textit{action}.}
    \Description{Stacked bars show preference rankings for each modality and action. EmbleMR receives the most first-place rankings for Search, Save, and Capture; UI for Translate and Anchor; and Voice+Gaze for Ask. Compare splits first-place rankings equally between EmbleMR and UI, with every participants ranked last.}
    \label{fig:ux_ranking}
\end{figure*}

\subsubsection{\rev{User Experience Ratings}}
Figure~\ref{fig:ux_results} presents participants' ratings of user experience for each \textit{action} and \textit{modality}. We analyzed each measure with the same two-way ART ANOVA and ART-C procedure used for interaction time. \rev{For measures with a significant main effect of \textit{modality}, we conducted overall pairwise comparisons across actions (Table~\ref{tab:stat-overall}). For measures with a significant \textit{action} $\times$ \textit{modality} interaction, we conducted action-specific pairwise comparisons within each action (Table~\ref{tab:stat-pair}). All pairwise comparisons were Holm-adjusted. For brevity, we omit results related to the main effect of \textit{action}, and the key findings are as follows:}

\begin{itemize}[leftmargin=10pt]
    
    \item Ease of Use showed no main effect ($p=.84$) but did reveal a significant interaction ($F(12,220)=5.28$, $p<.001$, $\eta_p^2=.224$). Examining the \textit{actions} individually, we found \textit{Voice+Gaze} was rated less easy to use than \textit{EmbleMR} and \textit{UI} for \textit{Compare} ($p\le.007$), whereas \textit{UI} was rated less easy to use than \textit{EmbleMR} for \textit{Save} and \textit{Capture} ($p\le.007$).
    
    \item Social Acceptability showed a relatively large main effect ($F(2,220)=52.19$, $p<.001$, $\eta_p^2=.32$) and no interaction. Overall pairwise comparisons showed that \textit{UI} was rated more socially acceptable than \textit{EmbleMR} ($p<.001$), which was, in turn, \rev{more acceptable} than \textit{Voice+Gaze} ($p=.003$). 
    
    \item Physical Demand showed a main effect ($F(2,220)=12.20$, $p<.001$, $\eta_p^2=.100$) but no significant interaction ($p=.094$). \textit{Voice+Gaze} was rated less physically demanding than both \textit{EmbleMR} and \textit{UI} ($p<.001$).
    
    \item Mental Demand showed a main effect ($F(2,220)=6.80$, $p=.001$, $\eta_p^2=.058$) and a significant interaction ($F(12,220)=2.93$, $p<.001$, $\eta_p^2=.138$). \textit{Voice+Gaze} was rated lower than \textit{EmbleMR} and \textit{UI} overall ($p=.004$), with a specific difference observed in \textit{Compare} action ($p\le.048$). In addition, \textit{UI} was rated as more mentally demanding than \textit{EmbleMR} for the \textit{Save} action ($p=.015$).
    
\end{itemize}

\subsubsection{\rev{Preference Rankings}}
Preference rankings also varied by action (Figure~\ref{fig:ux_ranking}). \textit{EmbleMR} was most often ranked first for \textit{Search} (6/12), \textit{Save} (6/12), and \textit{Capture} (7/12), \textit{UI} for \textit{Translate} (6/12) and \textit{Anchor} (8/12), and \textit{Voice+Gaze} for \textit{Ask} (8/12). For \textit{Compare}, participants were evenly divided between \textit{EmbleMR} and \textit{UI} (6/12 each), while \textit{Voice+Gaze} was relegated to last by all 12 participants. Aggregated across actions, \textit{EmbleMR} and \textit{UI} received an equivalent number of the top-ranked places (31 vs. 32 of 84), but \textit{EmbleMR} was ranked as third less often (21 vs.\ 27 for \textit{UI} and 36 for \textit{Voice+Gaze}). Notably, preferences did not simply follow interaction time: \textit{UI} was most preferred for \textit{Translate} despite \textit{EmbleMR} being significantly faster, and for \textit{Anchor} despite no temporal difference, suggesting that factors beyond speed affected participants' rankings.

\begin{table*}[t]
    \centering
    \caption{\rev{Two-way aligned rank transform (ART) ANOVA results for Interaction Time and user experience ratings ($N=12$). For measures with a significant main effect of \textit{modality}, Holm-adjusted ART-C pairwise comparisons between modalities are reported across actions. The degrees of freedom are $(6,220)$ for \textit{action}, $(2,220)$ for \textit{modality}, and $(12,220)$ for their interaction. E = \textit{EmbleMR}, U = \textit{UI}, and V = \textit{Voice+Gaze}.}}
    \Description{Rows represent Interaction Time and four user experience measures. Columns report F-statistics, p-value, and partial eta squared for main effects of action, modality, and their interaction, along with overall pairwise comparisons for modality. Significant main effects of modality are observed except for Ease of Use. Significant interactions are observed for Interaction Time, Ease of Use, and Mental Demand.}
    \label{tab:stat-overall}
    {\sffamily\small
        \begin{tabular}{@{}l rrr rrrl rrr@{}}
        \toprule
        & \multicolumn{3}{c}{\textit{Action}}
        & \multicolumn{4}{c}{\textit{Modality}}
        & \multicolumn{3}{c}{\textit{Action} $\times$ \textit{Modality}} \\
        \cmidrule(lr){2-4}\cmidrule(lr){5-8}\cmidrule(lr){9-11}
        Measure
        & $F$ & $p$ & $\eta_p^2$
        & $F$ & $p$ & $\eta_p^2$ & Overall pairwise comparisons
        & $F$ & $p$ & $\eta_p^2$ \\
        \midrule
        Interaction Time
        & 109.37 & $<.001$ & .749
        & 145.57 & $<.001$ & .570 & all pairs $p<.001$
        & 19.57  & $<.001$ & .516 \\
        Ease of Use
        & 4.69 & $<.001$ & .113
        & 0.17 & $.841$  & .002 & --
        & 5.28 & $<.001$ & .224 \\
        Social Acceptability
        & 1.18 & $.316$  & .031
        & 52.19 & $<.001$ & .322 & E--V: $p=.003$, others: $p<.001$
        & 0.79 & $.659$  & .041 \\
        Physical Demand
        & 3.44 & $.003$  & .086
        & 12.20 & $<.001$ & .100 & E--U: $p=.691$, others: $p<.001$
        & 1.60 & $.094$  & .080 \\
        Mental Demand
        & 4.78 & $<.001$ & .115
        & 6.80 & $.001$  & .058 & E--U: $p=.871$, others: $p=.004$
        & 2.93 & $<.001$ & .138 \\
        \bottomrule
    \end{tabular}}
\end{table*}

\begin{table*}[t]
    \centering
    \caption{\rev{Action-specific Holm-adjusted ART-C pairwise comparisons between modalities for measures with a significant \textit{action} $\times$ \textit{modality} interaction (Table~\ref{tab:stat-overall}). Comparisons were conducted separately within each action. All values are adjusted p-values. E = \textit{EmbleMR}, U = \textit{UI}, and V = \textit{Voice+Gaze}.}}
    \Description{Rows represent seven actions. Columns report Holm-adjusted p-values for the three modality pairs across Interaction Time, Ease of Use, and Mental Demand, which showed significant interactions. Significant differences in Interaction Time occur for all actions except Save. Significant differences for user experience are concentrated in Compare, especially for UI and Voice+Gaze pairs.}
    \label{tab:stat-pair}
    {\sffamily\small
        \begin{tabular}{@{}l rrr rrr rrr@{}}
        \toprule
        & \multicolumn{3}{c}{Interaction Time}
        & \multicolumn{3}{c}{Ease of Use}
        & \multicolumn{3}{c}{Mental Demand} \\
        \cmidrule(lr){2-4}
        \cmidrule(lr){5-7}
        \cmidrule(lr){8-10}
        \textit{Action}
        & E--U & E--V & U--V
        & E--U & E--V & U--V
        & E--U & E--V & U--V \\
        \midrule
        \textit{Search}
        & $.218$ & $<.001$ & $<.001$
        & $.742$ & $.406$ & $.488$
        & $1.000$ & $1.000$ & $1.000$ \\

        \textit{Ask}
        & $.003$ & $.002$ & $<.001$
        & $.370$ & $.072$ & $.370$
        & $.267$ & $.447$ & $.073$ \\

        \textit{Compare}
        & $.009$ & $<.001$ & $<.001$
        & $.228$ & $.007$ & $<.001$
        & $.115$ & $.048$ & $<.001$ \\

        \textit{Translate}
        & $.042$ & $<.001$ & $<.001$
        & $.770$ & $.707$ & $.770$
        & $1.000$ & $1.000$ & $1.000$ \\

        \textit{Anchor}
        & $.366$ & $<.001$ & $<.001$
        & $.198$ & $.853$ & $.198$
        & $.668$ & $.201$ & $.668$ \\

        \textit{Save}
        & $1.000$ & $1.000$ & $1.000$
        & $.004$ & $.840$ & $.005$
        & $.015$ & $.267$ & $.267$ \\

        \textit{Capture}
        & $.879$ & $<.001$ & $<.001$
        & $.007$ & $.345$ & $.069$
        & $.631$ & $.631$ & $.937$ \\
       
        \bottomrule
    \end{tabular}}
\end{table*}
\subsubsection{Qualitative Findings}
An inductive, data-driven thematic analysis~\cite{braun2006thematic} was conducted on the transcripts of the semi-structured interviews administered at the end of the study. All interviews were conducted in the local language, audio-recorded, and transcribed; transcripts were verified against the recordings before analysis. The first author performed initial coding of the transcripts, identifying 41 unique codes. The second author then clustered these codes into 7 themes based on their similarities. The first four themes cover cross-cutting issues, while the final three target specific pain-points that emerged for each modality. All illustrative quotes have been translated into English for reporting.

\paragraph{\textbf{Theme 1: Task-dependent Preferences}}
Participants generally described modality preferences based on each action's characteristics rather than identifying a single modality as universally superior. \textit{Voice+Gaze} was preferred when the input was inherently verbal, or the goal was considered open-ended. For \textit{Ask}, for example, P4 noted, ``\textit{It's no different from voice search, so voice was much easier than a gesture}''. Similarly, P6 explained, ``\textit{For complex tasks where I have to phrase a long question, voice was comfortable}''. \textit{EmbleMR} was preferred for quick actions with a clear physical metaphor. ``\textit{Capture was easy because it used the same hand shape you make when framing a photo}'' (P12), while ``\textit{Anchor was good because it feels like pinning something}'' (P10). \textit{Compare} was also frequently preferred with gesturing (P4, P10, P12) as it was considered easy to specify two objects. In contrast, \textit{UI} was considered familiar and reliable, qualities appreciated when a gesture felt difficult or unfamiliar: ``\textit{If the gesture is complicated or unnatural, I tend to prefer the UI}'' (P6).

\paragraph{\textbf{Theme 2: Behavioral Adaptation to System Sensing}}
Participants frequently modified their gaze, speech, or gestures when they were uncertain whether the system would correctly interpret their input. During \textit{Voice+Gaze}, several participants reported deliberately stabilizing their gaze. ``\textit{I consciously tried not to let my gaze move when I was looking at an object}'' (P8), ``\textit{I tried to keep looking at one place because I thought moving my gaze might make it focus on something else}'' (P9). Participants were also sensitive to the different underlying implementations: \textit{EmbleMR} relied on gaze points extracted from an entire input, while \textit{Voice+Gaze} followed the reference implementation~\cite{lee2024gazepointar} and used a closing gaze point. This contrast corresponded to the difference between a more fluid, natural gaze experience and one perceived to be more stilted and artificial: ``\textit{With \textit{EmbleMR}, I only have to look briefly, but with \textit{Voice+Gaze}, I have to keep looking until I finish speaking}'' (P1).

In addition to these gaze behaviors, participants also modified their speech to accommodate the system. P1 tried to speak more clearly than usual, P2 reported making their pronunciation more precise, and P4 tried to speak in as complete a sentence as possible, because they were unsure how effectively the system would interpret more flowing natural speech. P6 similarly reported speaking more clearly and loudly to improve recognition and questioned how reliably \textit{Voice+Gaze} would work in real-world or noisy environments. Similar adaptations occurred with gesturing. P2 reported performing unfamiliar gestures at an expanded scale and as precisely as possible, while P10 lowered the speed and carefully articulated the shape of gestures after experiencing recognition errors. This was particularly noticeable for mid-air gestures: ``\textit{Because I’m drawing it in the air, I kept wondering about whether I was actually drawing it properly}'' (P10). These responses indicate that participants did not just issue inputs naturally, but actively calibrated their behavior based on how they believed the system operated.

\paragraph{\textbf{Theme 3: Semantic Feedback}}
Participants distinguished between knowing that an input had been detected and understanding whether the system had interpreted it as the intended target or action. This distinction was especially visible in \textit{EmbleMR} and \textit{Voice+Gaze}, where an auditory cue would confirm that an input action had been detected without providing semantic feedback about what the system had actually understood. During \textit{Compare}, for example, P11 noted that ``\textit{with EmbleMR and Voice, it was difficult to know whether the objects had actually been correctly specified until the final result appeared}''. This uncertainty was particularly pronounced at the target-grounding level. In \textit{Voice+Gaze}, P3 was unsure ``\textit{how long I had to look at it for the object to be selected},'' and therefore began explicitly naming the target. For \textit{EmbleMR}, P6 similarly explained, ``\textit{Gesture recognition itself seemed reliable, but I didn’t know whether my gaze was exactly targeting that object}.'' In contrast, \textit{UI} made the target state explicit (P2) due to its gaze-responsive bubble. As P11 put it, ``\textit{when I looked at [a bubble], the circle became larger, so I could tell where my gaze was}''. Several participants surfaced these problems as requests for visual feedback about \textit{EmbleMR}'s state. P10, for example, wanted visual feedback during the \textit{Translate} and \textit{Search} actions because the system gave no indication of what had gone wrong when recognition failed.

\paragraph{\textbf{Theme 4: Social Acceptability}}
Participants did not converge on a single condition as universally appropriate for public use. Large mid-air gestures were concerning for some participants because they could attract attention: ``\textit{It's a bit embarrassing because the motion is large and visible}'' (P1). P6 similarly suggested that conspicuous gestures would feel awkward in everyday use and P10 similarly described two-handed gestures as exaggerated. Participants also observed that \textit{Capture} required prominent arm movements, leading one participant to comment that repeated use could become tiring (P6), while another suggested that \textit{Compare} could become difficult when two targets were far apart due to the large hand motions that would be required. While these comments partially reflect misunderstandings (in \textit{EmbleMR}, gaze selects targets and hand gesture scale and location are not used), they also highlight the challenges of enabling users to form a valid mental model of the system's operation. Unsurprisingly, \textit{Voice+Gaze} also raised related social acceptability concerns: ``\textit{If I’m alone I’d use voice, but not with someone next to me}'' (P10). P12 likewise considered speaking aloud potentially awkward in crowded environments. \textit{UI} was often viewed as relatively unremarkable because it could be operated with discreet pinch movements. Finally participants noted that norms change. P1 noted widespread earphone use is making speaking alone socially acceptable, while P2 similarly expected unfamiliar interaction behaviors to become normalized if smart glasses become widespread. 

\paragraph{\textbf{Theme 5: Object Grounding Failures in Voice}}
Participants struggled with \textit{Voice+Gaze} when specifying targets, finding the cadence between gaze and speech references to be tricky to master. For example, in \textit{Compare}, four participants (P1, P4, P8, P10) switched their gaze to the middle of the two objects they were contrasting, while two participants (P2, P10) worked to make their utterances more explicit by naming or spatially describing the two targets. P3 noted this was a response to uncertainty about whether the system correctly understood the intended target. P1 proposed resolving this problem by structuring the \textit{Compare} action into explicit sequential steps: ``\textit{I’m going to compare two things, so fix this one first … now fix this one … then compare them}'' (P1). These behaviors suggest that the main difficulty was not simply telling the system what to do, but making clear which objects the user was referring to as the interaction progressed.

\paragraph{\textbf{Theme 6: Semantic Mapping in EmbleMR}}
Participants’ experiences with \textit{EmbleMR} varied substantially across actions. Gestures with a recognizable physical metaphor were generally perceived as straightforward and understandable, whereas more abstract mappings were harder to recall and interpret. For \textit{Search}, P8 described the circular motion as relatively abstract because it did not immediately suggest searching, while P4 similarly noted that drawing a circle carries multiple possible meanings. \textit{Save} was also difficult for some participants to associate with note taking: ``\textit{It didn’t intuitively feel like writing a note}'' (P9). While such concerns are common for newly introduced gesture sets~\cite{nielsen2004gesture}, these observations highlight the importance of designing and selecting a limited set of general-purpose interaction primitives to support \textit{EmbleMR}'s object-centric interaction. 

\paragraph{\textbf{Theme 7: Clutter and Occlusion in UI}}
\textit{UI} was familiar and reliable because selectable objects and functions were explicitly represented. However, participants repeatedly encountered interference between the object bubbles, menus, and result panels. P1 described frustration when overlapping panels occluded the menu and required additional actions to adjust the interface layout. Similarly, P2 observed ``\textit{when saving or capturing, the bubble and the pop-up screen overlapped, so it was hard to select the one I wanted}'', while P7 described an attempt to interact with a saved note that frustratingly reactivated the underlying object bubble. P11 also reported accidentally selecting neighboring bubbles when several were visible and noted substantial overlap between the bubble and \textit{Save} interface. Participants also questioned whether persistent bubble representations would scale to denser everyday environments. P2 observed that displaying bubbles for every recognized object would make objects harder to distinguish, while P1 similarly anticipated difficulty when many objects were present. P12 noted that ``\textit{UI worked well when information could be displayed directly, but became inconvenient when there are several things and they overlap}'' (P12). Thus, while participants appreciated the explicit state information provided by \textit{UI}, they simultaneously identified visual overlap, accidental selection, and additional navigation steps as concerning sources of friction.

\section{Discussion and Design Guidelines}
This paper explored gaze-gesture multimodal interaction for real-world object-centric tasks in MR through a GES that proposed a novel gesture set and a comparative evaluation of the resulting system, \textit{EmbleMR}, against \textit{UI} and \textit{Voice+Gaze} baselines. While \textit{EmbleMR} achieved the fastest aggregate task performance, a breakdown of the results reveals a more nuanced story: each modality had its own strengths and weaknesses. \textit{EmbleMR} was fast, consistent, and effective, but excelled when simple, understandable gestures achieved quick, atomic operations. In contrast, \textit{Voice+Gaze} was preferred for more complex or prolonged requests, and \textit{UI} was favored for its familiarity, understandability, and clear feedback. In contrast, some of the \textit{EmbleMR} gestures were reportedly challenging to recall or execute, highlighting that the outcomes of a GES should be viewed as the starting point for design, not as an endpoint~\cite{huang2026take, xia2022iteratively}, as such sets may omit practical concerns such as gesture distinctiveness or implementation feasibility. Similarly, it was cumbersome to articulate spatial information with \textit{Voice+Gaze}, and the rhythms of correctly aligning speech and gaze were hard to understand and master. Finally, while operations in \textit{UI} were clear, the cost of that clarity was clutter, which led to unexpected errors and additional interface management tasks. Taken together, these results suggest that effective object-centric interaction in MR will need to carefully match modalities to actions, playing to the strengths of each. Reflecting this observation, our discussion first relates our baseline to prior work, then presents a series of design guidelines that synthesize our quantitative and qualitative findings into recommendations for future designs in this space.

\subsection{Contextualizing Observed Results}
\rev{While differences in method preclude direct comparisons, the studies introducing our baselines provide qualitative context for our results. In \textit{XR-Objects}~\cite{dogan2024augmented}, the authors report participants completed a sequence of six object-centered tasks in 217.5\,s using their UI-based system and 286.3\,s using a voice assistant, times that correspond to roughly 36.3\,s and 47.7\,s per task. In \textit{GazePointAR}~\cite{lee2024gazepointar}, an open-ended query task in a cooking scenario yielded a task completion time of 37.4\,s ($SD=11.6$). Averaged across the seven actions, interaction time in our study was 12.66\,s ($SD=2.55$) for \textit{EmbleMR}, 13.15\,s ($SD=3.77$) for \textit{UI}, and 24.97\,s ($SD=5.9$) for \textit{Voice+Gaze}. Our faster times compared to \textit{XR-Objects} likely reflect protocol and implementation variations: \textit{XR-Objects} ran on a smartphone rather than an HMD, organized tasks in a prolonged sequence, and may have involved back-end latencies. Regardless, the gap between \textit{UI} and \textit{Voice+Gaze} in our study is consistent with the one observed in \textit{XR-Objects}. Based on this analysis, we conclude our baseline implementations provided reasonable reference points against which to contrast \textit{EmbleMR} and explore the design space of object-centered MR interactions.}

\subsection{Design Guidelines}

\paragraph{\textbf{DG1: Match Modalities to Actions and Contexts.}}
Different modalities afford different actions. Designers should select modalities for each action based on a careful consideration of what the user needs to express to achieve their desired goal~\cite{oviatt1999ten}. Voice, alone, is unmatched for open-ended questions with obvious targets, whereas UI and gestures are a better fit for actions on specific objects that are endpoints in and of themselves. In addition, when selecting modalities, input speed matters, but preference can also contradict it. For example, in our study, participants preferred \textit{UI} for \textit{Translate} and \textit{Anchor}, likely due to its perceived precision, although \textit{EmbleMR} was faster. It is also important to consider context---actions that are preferred in one context, such as \textit{Voice+Gaze} in the home, may be viewed as unsuitable in another, such as a public space (Theme~4). This observation is consistent with prior work suggesting that users adapt their preferred input modalities based on both their physical ~\cite{Cha17context} and social~\cite{easwara2015privacy} context, and also suggests that future MR systems that support object-based interactions may need to accommodate multiple redundant input modalities as participants may dynamically adapt their input styles on the go. 

\paragraph{\textbf{DG2: Gestures Flow into Manipulation.}}
\textit{EmbleMR} gestures bring the hands into focus and can seamlessly flow into follow-up manipulations that set parameters, make refinements or add extensions. The idea is exemplified by prior work on \textit{Hand Interfaces} that uses an object-like hand pose both to retrieve a tool and to control it, such as forming scissors and then closing the fingers to cut~\cite{pei2022hand}. We saw similar potential with \textit{EmbleMR}'s \textit{Capture} action: users made the pose to initiate the shot, then continued moving their hands to frame it. Similarly, in \textit{Compare}, specifying targets with each hand and then bringing them together was typically executed as a single, smooth, coordinated compound action. Future designers should also consider how gestural interaction flows could be enriched by, for example, integrating explicit UI and command systems, such as \textit{PalmGazer}'s~\cite{pfeuffer2023palmgazer} hand-tethered menu, or, in the case of single-handed gestures, how the off-hand could be used to specify or modulate additional parameters~\cite{lystbaek2024hands}. These recommendations are informed by the strong performance and ratings for both \textit{EmbleMR} and \textit{UI} in our study: future interfaces in this space need to combine the best of both these approaches. 

\paragraph{\textbf{DG3: Decompose Multi-Stage Actions.}}
Multi-stage actions require explicit structure. Our \textit{EmbleMR} and \textit{UI} conditions for \textit{Compare} required users to explicitly specify the first object and then the second, a fixed sequential pattern that benefited users. \textit{PinchCatcher} similarly supports multi-object selection through successive individual selections~\cite{kim2025pinchcatcher}. In contrast, \textit{GazePointAR} notes that a key limitation of its decision to capture gaze only immediately after a voice query is that it omits changes in visual attention that occur during speech, thus potentially missing references~\cite{lee2024gazepointar}. We observed this behavior in our study, with participants struggling to align gaze cues with their speech and responding by naming or spatially describing items rather than looking at them, but eventually leading the highest frequent error occurs for \textit{Voice+Gaze} (see Appendix~\ref{app:error}). This issue was particularly pronounced for multi-object referencing in \textit{Compare}, which required specifying two objects (Theme~5).
\rev{Integrating gaze throughout the utterance, for example by adapting \textit{EmbleMR}'s approach of snapping an initial image and mapping subsequent motions to it, could help address this issue. However, this may not scale to protracted speech inputs that may involve substantial or even oscillating head motions. Therefore, we recommend designers provide a clear sequence for specifying each target, for example through explicit selection steps or simple, repetitive voice commands~\cite{bashar2026eyes}. In sum, for coordinating interactions with multiple real-world objects in MR, a clear process for temporally separating each object reference is needed, as inferring all targets from a single gaze or a current forward camera sample leads to confusion, with users failing to understand how to unambiguously signal their intent.}

\paragraph{\textbf{DG4: Visualize State but Avoid Clutter.}}
Object-centered MR interactions embed a fundamental tension: while users do not want to clutter their view, they seek feedback on which actions are available in general and, more specifically, in direct response to their inputs. This is unsurprising: both feedforward~\cite{vermeulen2013crossing} and feedback~\cite{shneiderman1983direct} are fundamental aspects of interface design. To balance these concerns, designers should make the interpreted target and recognized action visible while minimizing the information displayed at each stage. For gaze targeting, a simple point cursor may help users correct tracking offset and reduce selection errors~\cite{choi2026investigating}. However, such feedback should be selectively applied, such as only when an input is already underway, as prior work also reports gaze cursors can lead to cursor-chasing behaviors and reduced preference ratings~\cite{fernandes2025}. An alternative option would be to indicate what the user is looking at by highlighting the target object~\cite{tsai2026uncertain}, as implemented in our \textit{UI} condition. However, as our participants noted, clutter remains a concern with such a technique. One approach to mitigate this may be to add latency - delay highlight appearance on a target that intersects gaze for a short period of time, so that the display stays clear during rapid visual scanning, while still providing effective cues during prolonged fixations. Beyond gaze-related feedback, gesture inputs should also be visualized using techniques such as path traces or information about the candidate input actions~\cite{fennedy2021octopocus}. For UI panels, automatic, adaptable layout and placement will be required to avoid obscuring relevant objects or ongoing activities~\cite{li2024situationadapt}. In addition, users should also be able to reposition panels if their placement becomes obstructive~\cite{pei2024ui}. These recommendations stem from participant feedback about their uncertainty regarding what the \textit{EmbleMR} and \textit{Voice+Gaze} systems in our study had understood despite acknowledgment that input had occured (Theme~3), as well as the frustration they reported with overlapping UI panels and unintended input (Theme~7).

\section{Limitations and Future Work}
There are numerous limitations to our work. \rev{Our GES involves a first round of interface proposals whose usability may benefit from further iteration, testing, and refinement. Biases in such methods are also arguably inevitable. As \citeauthor{morris2014reducing}~\cite{morris2014reducing} noted, priming sessions may themselves introduce bias. For example, the hands-on experience with \textit{circle-to-search} we provided to participants may have unduly influenced participants' gesture proposals. Consequently, follow-up GES should be conducted to confirm or refine the gestures proposed in this paper.}

\rev{Beyond these foundational issues, we note that in our second study we omitted \textit{Operate} referents to restrict our attention to a smaller, more focused set; a follow-up study examining them would be a valuable way to extend our understanding of how to engage with IoT devices using the techniques proposed in this paper. The different gaze-integration strategies of \textit{Voice+Gaze} and \textit{EmbleMR} also limited our ability to isolate the contribution of input modality on performance, particularly for \textit{Compare}. Evaluating a version of \textit{Voice+Gaze} that integrates gaze throughout the utterance would provide a more closely matched comparison. Another limitation is the relatively small sample size ($N=12$). A supplementary sensitivity analysis using G*Power~\cite{faul2009gpower} ($\alpha=.05$, power $=.80$,
repeated-measures correlation $=.50$, and $\epsilon=1$) yielded minimum detectable effect sizes of $f=.392$ and $f=.298$ for the main effects of \textit{modality} and \textit{action}, respectively, indicating sensitivity to medium-to-large effects. As these estimates are based on conventional repeated-measures ANOVA rather than ART ANOVA, these estimates only approximate statistical sensitivity. Smaller effects may have gone undetected, and non-significant differences should not be interpreted as evidence of equivalence between modalities.}

Furthermore, while effective for our study, our implementation integrated numerous disparate modules and is likely too fragile for real-world deployment. Our summative evaluation was conducted in a controlled indoor environment with a fixed, limited set of objects and tasks. Real-world settings will introduce greater visual clutter~\cite{lee2020effects, gabbard2006effects}, movement~\cite{shin2025using, shin2025stabilizar}, noise, and social constraints~\cite{rico2010usable, hsieh2016designing}, which may affect the relative performance and usability of all interaction techniques studied in this work. Future work should therefore evaluate object-centered MR interaction in more diverse and ecologically valid environments. \rev{To facilitate deployment in such settings without relying on an external computer, it is also important to assess whether on-device segmentation and depth estimation can achieve sufficiently low latency for standalone headset operation; enabling fully on-device operation is an important next step for this work.}

Finally, our study captures only short-term use after a brief tutorial and, therefore, does not account for learning and adaptation over time. As users become familiar with a gesture vocabulary and system behavior, interaction speed and fluency may improve~\cite{markussen2014vulture}; conversely, performing repeated mid-air gestures may lead to fatigue or reduced comfort over time. As these effects may influence the relative advantages of each modality, longer-term studies are needed to understand how performance, experience, and preference evolve with continued use.

\section{Conclusion}
We presented \textit{EmbleMR}, a gaze--gesture multimodal interaction technique for real-world object-centric tasks in MR, in which gaze grounds the target object and a hand gesture specifies the intended action. Through a gesture elicitation study, we derived a user-defined gesture dictionary for object-centric referents, implemented it as an open-source pipeline on the Android XR platform, and compared it against \textit{UI} and \textit{Voice+Gaze} interactions across seven tasks with 12 participants. \textit{EmbleMR} was the fastest and most consistent condition overall and was never significantly slower than \textit{UI}, yet no condition was best for every task: \textit{Voice+Gaze} excelled at open-ended queries, and \textit{UI} remained the most socially acceptable. Drawing on the quantitative results and post-study interviews, we present four design guidelines centered on matching modalities to task structure, merging gestures into follow-up manipulation, structuring compound actions, and visualizing the system's interpretation. We believe these findings and our open-source implementation can support the design of object-centric interaction for the next generation of MR HMDs.

\section*{Generative AI Use Disclosure}
The authors used generative AI tools (ChatGPT-5) to improve language and readability in some parts of the manuscript and find or summarize papers on a specific topic. All outputs were reviewed and verified by the authors.

\bibliographystyle{ACM-Reference-Format}
\bibliography{reference}

\appendix

\section{\rev{Objective Errors}}
\label{app:error}

\rev{This appendix documents error counts during Study 2. Participants could retry unsuccessful attempts within each trial. We therefore report the number of trials containing at least one error of each type. A \textit{recognition error} occurred when the system failed to recognize the intended action; a \textit{target object error} occurred when it grounded the wrong physical object. A single trial could contribute to both error categories. Table~\ref{tab:errors} summarizes the results by action and modality. No target object errors were observed with \textit{UI}, and only three trials contained such errors with \textit{EmbleMR}. Target object errors were concentrated in \textit{Voice+Gaze}, particularly \textit{Compare}, which accounted for 31 of the 42 affected trials. Trials containing recognition errors were least frequent overall with \textit{UI} (21 trials, compared with 29 each for \textit{EmbleMR} and \textit{Voice+Gaze}). \textit{Voice+Gaze} also required the most retries (102, compared with 35 for \textit{EmbleMR} and 23 for \textit{UI}), including 58 in \textit{Compare}. These comparisons are descriptive, so we did not conduct statistical tests on the error measures.}

\begin{table*}[ht]
    \centering
    \small\sffamily
    \caption{\rev{Interaction errors and retries by action and modality ($N=12$; 36 trials per action--modality combination, 756 in total) in Study 2. Referent and target object error columns report the number of trials containing at least one error of the corresponding type. Repeated occurrences of the same error type within a trial were counted once. Retries reports the total number of additional attempts beyond the initial attempt, including multiple retries within a single trial.}}
    \Description{The table reports trials containing recognition errors and target object errors, and retries across seven actions and three modalities. Across 252 trials per modality, recognition errors occurred in 29 trials with EmbleMR, 21 with UI, and 29 with Voice+Gaze; target object errors occurred in 3 trials with EmbleMR, 0 with UI, and 42 with Voice+Gaze; retries were 35 for EmbleMR, 23 for UI, and 102 for Voice+Gaze.}
    \label{tab:errors}
    \begin{tabular}{l rrr rrr rrr}
        \toprule
        & \multicolumn{3}{c}{Recognition errors} & \multicolumn{3}{c}{Target object errors} & \multicolumn{3}{c}{Retries} \\
        \cmidrule(lr){2-4} \cmidrule(lr){5-7} \cmidrule(lr){8-10}
        Action & \textit{EmbleMR} & \textit{UI} & \textit{Voice+Gaze} & \textit{EmbleMR} & \textit{UI} & \textit{Voice+Gaze} & \textit{EmbleMR} & \textit{UI} & \textit{Voice+Gaze} \\
        \midrule
        \textit{Search}    & 1 & 2 & 0   & 0 & 0 & 3    & 2 & 2 & 5 \\
        \textit{Ask}       & 5 & 2 & 13  & 1 & 0 & 5    & 6 & 2 & 24\\
        \textit{Compare}   & 3 & 4 & 9   & 2 & 0 & 31   & 5 & 4 & 58\\
        \textit{Translate} & 4 & 2 & 0   & 0 & 0 & 2    & 4 & 2 & 2 \\
        \textit{Save}      & 4 & 5 & 5   & 0 & 0 & 0    & 4 & 5 & 9 \\
        \textit{Anchor}    & 7 & 1 & 2   & 0 & 0 & 1    & 7 & 2 & 4 \\
        \textit{Capture}   & 5 & 5 & 0   & 0 & 0 & 0    & 7 & 6 & 0 \\
        \midrule
        Overall            & 29 & 21 & 29 & 3 & 0 & 42  & 35 & 23 & 102\\
        \bottomrule
    \end{tabular}
\end{table*}

\section{Post-Study Interview Questions}
\label{app:interview}

After completing all experimental conditions, participants took part in a semi-structured interview. We asked the following questions:

\begin{enumerate}[leftmargin=20pt]
    \item Which of the three interaction modalities felt the most natural and intuitive? Why?
    \item Which modality allowed you to select the target object with the greatest confidence? How did you determine that the intended object had been selected?
    \item When an incorrect object was selected, which modality was the most frustrating? How easy or difficult was it to correct the selection or retry the interaction?
    \item Did you ever change your gaze, gesture, voice, or other behavior to make it easier for the system to understand your intention?
    \item Did you experience any difficulty remembering or accurately performing the gestures? Did repeated gesture use cause any fatigue or physical burden?
    \item When using the UI, were there situations where too many candidate objects or overlapping UI elements made it difficult to find or select the intended object?
    \item If you were using smart glasses in everyday life, which modality would you prefer for each task? Would your choice depend on the location or situation?
    \item If you used the system every day for a month, do you think your current preferences would change? Why or why not?
    \item Are there any other aspects of the input methods, target-selection process, or system feedback that you would like to see improved?
\end{enumerate}

\end{document}